\documentclass[11pt,a4paper]{article}
\usepackage[T1]{fontenc}
\usepackage{lmodern,microtype,amsmath,amssymb,amsthm}
\usepackage[margin=25mm]{geometry}
\usepackage{xcolor,tikz}
\usepackage{float}
\floatstyle{ruled}
\newfloat{algorithm}{htbp}{loa}
\floatname{algorithm}{Algorithm}
\floatstyle{plain}
\newcounter{algline}
\newenvironment{pseudocode}[2]{%
  \small\raggedright\setlength{\parindent}{0pt}%
  \textbf{Input}\enspace #1\par
  \textbf{Output}\enspace #2\par\smallskip
  \setcounter{algline}{0}%
}{\par}
\newcommand{\AlgStep}[1][0em]{%
  \par\stepcounter{algline}\hangindent=\dimexpr2.2em+#1\relax
  \makebox[1.4em][r]{\footnotesize\arabic{algline}}\hspace{.8em}\hspace{#1}\ignorespaces}
\usepackage[colorlinks=true,linkcolor=black,citecolor=black,urlcolor=blue!45!black]{hyperref}
\hypersetup{pdftitle={A graph characterization of totally equimodular matrices},pdfauthor={Francesco Pisanu}}
\newtheorem{theorem}{Theorem}[section]
\newtheorem{corollary}[theorem]{Corollary}
\newcommand{\signs}{\{0,\pm1\}}
\newcommand{\trinv}{^{-\mathsf T}}
\newtheorem{lemma}[theorem]{Lemma}

\newcommand{\tr}{^{\mathsf T}}
\newcommand{\Ftwo}{\mathbb F_2}
\newcommand{\one}{\mathbf 1}
\newcommand{\colsep}{\;\,}
\newcommand{\NP}{\ensuremath{\mathcal{NP}}}
\definecolor{graphink}{HTML}{2D3941}
\definecolor{graphrow}{HTML}{E5F0F1}
\definecolor{graphcol}{HTML}{F9F1E5}
\definecolor{graphneg}{HTML}{953E31}
\tikzset{
  manuscript graph/.style={font=\small,every path/.style={line width=.75pt,draw=graphink}},
  vertex/.style={circle,draw=graphink,fill=white,minimum size=5.5mm,inner sep=0pt},
  row mark/.style={vertex,fill=graphrow},
  column mark/.style={vertex,rectangle,fill=graphcol},
  negative edge/.style={draw=graphneg,dash pattern=on 2.6pt off 1.5pt},
  panel label/.style={font=\small,align=center},
}
\newcommand{\exceptionmatrix}[2]{%
  \begin{tikzpicture}[baseline=(current bounding box.center),
                     font=\footnotesize,inner sep=0pt,outer sep=0pt]
    \pgfmathtruncatemacro{\lastrow}{#1-1}
    \ifnum#2=0 \def\dx{.515}\else \def\dx{.43}\fi
    \def\dy{.447}
    \pgfmathsetmacro{\rightbracket}{(#1-#2+1)*\dx+.085}
    \pgfmathsetmacro{\bottom}{-(#1-#2-.50)*\dy}
    \foreach \x/\d in {0/1,\rightbracket/-1}{
      \draw[graphink,line width=.53pt]
        ({\x+.07*\d},{.5*\dy}) -- (\x,{.5*\dy})
        -- (\x,\bottom) -- ({\x+.07*\d},\bottom);
    }
    \foreach \j in {#2,...,#1}{
      \pgfmathsetmacro{\xx}{(\j-#2+.5)*\dx+.085*(\j==#1)}
      \def\colink{graphink}%
      \ifnum#2=1 \ifnum\j=#1 \def\colink{graphneg}\fi\fi
      \node[text=\colink] at (\xx,.47) {$c_{\j}$};
      \foreach \i in {#2,...,\lastrow}{
        \pgfmathsetmacro{\yy}{-(\i-#2)*\dy}
        \ifnum\j=#2
          \node[text=graphink] at (-.30,\yy) {$r_{\i}$};
        \fi
        \pgfmathtruncatemacro{\hit}{(\i>0)*min(1,(\j==\i)
          +(\j==mod(\i,\lastrow)+1)+(\i==\lastrow)*(\j==#1))}
        \ifnum#2=0
          \ifnum\hit=1
            \node[graphink] at (\xx,\yy) {$-1$};
          \else
            \node[graphink] at (\xx,\yy) {$1$};
          \fi
        \else
          \ifnum\hit=1
            \node[text=\colink] at (\xx,\yy) {$1$};
          \else
            \node[graphink!68] at (\xx,\yy) {$0$};
          \fi
        \fi
      }
    }
  \end{tikzpicture}%
}
\title{A graph characterization of totally equimodular matrices}
\author{Francesco Pisanu\\[2pt]
  \small Venice School of Management, Ca' Foscari University of Venice, Italy\\
  \small\href{mailto:francesco.pisanu@unive.it}{francesco.pisanu@unive.it}\enspace$\cdot$\enspace
  \href{https://orcid.org/0000-0003-0799-5760}{ORCID 0000-0003-0799-5760}}
\date{}

\begin{document}
\maketitle

\begin{abstract}
A rational matrix $A$ is totally equimodular (TE) if, for every linearly independent set of rows, all nonzero maximal minors on those rows have the same absolute value.
Equivalently, the polyhedron $\{x:Ax\le b\}$ is box-totally dual integral for every rational right-hand side $b$.
In this paper, we describe the minimally non-TE $0,\pm1$ matrices up to permutations and sign changes of rows and columns.
Apart from two exceptions, each of them arises from a minimally non-totally unimodular matrix by adding a column of odd support, and deleting any row of this extension must leave a totally unimodular matrix.
This classification yields a graph characterization of total
equimodularity in terms of Eulerian obstructions in signed
bipartite graphs and their pivot graphs.
We also give a polynomial-time recognition algorithm for TE matrices
of arbitrary rank, provided that the support of the input matrix
admits a TE signing.
Furthermore, we characterize symmetric TE matrices and provide a polynomial-time recognition algorithm for them that does not require this promise.
\end{abstract}



\section{Introduction}

A rational matrix $A$ is \emph{totally equimodular} (TE) if, for every linearly independent set of rows, the nonzero maximal minors of the matrix formed by these rows have the same absolute value.
Total equimodularity arises in the study of box-totally dual integral polyhedra. There, as recalled below, it plays an analogous role to that of total unimodularity for box-totally dual integral systems.

\paragraph{Background.} A rational system $Ax\le b$ is \emph{totally dual integral} (TDI) if, for every integer vector $c$ for which $\max\{c\tr x:Ax\le b\}$ is finite, the dual $\min\{b\tr y:A\tr y=c,\ y\ge0\}$ has an integer optimum.
It is \emph{box-totally dual integral} (box-TDI) if $Ax\le b$, $\ell\le x\le u$, is TDI for every pair of rational bounds $\ell\le u$, with possibly unbounded components.
These properties were introduced by Edmonds and Giles~\cite{eg} in the context of min--max relations in submodular optimization.
Mainly, they differ in the fact that every rational polyhedron admits a TDI description~\cite[Theorem~22.6]{schrijver}, while the same no longer holds for box-TDI systems. Specifically, Cook~\cite{cook} proved that, for a polyhedron $P=\{x\colon Ax \le b\}$ such that $Ax \le b$ is box-TDI, every other TDI system $A'x\le b'$ describing $P$ is also box-TDI.
This motivates the geometric notion of \emph{box-TDI polyhedra}.

The flow formulation underlying the MaxFlow-MinCut theorem of Ford and Fulkerson~\cite{fordfulkerson} is a classical box-TDI system.
Similarly to this case, the vast majority of proofs of box-TDIness were derived from the total unimodularity of the constraint matrix in use, where an integral matrix $A$ is \emph{totally unimodular} (TU) if every square minor is $0$ or $\pm1$.
By Hoffman and Kruskal~\cite{hk}, $A$ is TU if and only if the system $Ax\le b$ is box-TDI for every integral $b$.
A more recent sufficient condition for box-TDIness is the \emph{equitable subpartition property} (ESP property), which is expressed in terms of collections of rows of the system.
It goes back to the work of Ding and Zang~\cite{dingzang} on cycle packing.
Chen, Chen and Zang~\cite{chenchenzang} applied it to hypergraph covering systems; Ding, Tan and Zang~\cite{dingtanzang}, studying the matching polytope, extended the criterion to general systems with nonnegative variables.
Yet, Lancini and Pisanu~\cite{esp} very recently proved that polyhedra that can be described by linear systems having the ESP property are a strict subclass of those being box-TDI.

Box-TDI polyhedra appeared in several recent contributions, e.g., edge-connectivity~\cite{edgebox}, box-perfect graphs~\cite{weakbox}, stable marriages~\cite{marriage} and perfect matchings~\cite{pmp}.
Each of these works relies on the characterization of box-TDI polyhedra given by Chervet, Grappe and Robert~\cite{cgr} in terms of \emph{equimodular} matrices, i.e., full row-rank matrices whose nonzero maximal minors agree up to sign.
On the complexity side, Ding, Feng and Zang~\cite{dingfengzang} proved that recognizing TDI systems and recognizing box-TDI systems are both co-\NP-complete.
The same holds for deciding whether the polyhedron defined by a given rational system is box-TDI~\cite{hardbox}.
A survey of box-TDIness can be found in Lancini and Pisanu~\cite{horizon}.

\paragraph{State-of-the-art.} Total equimodularity is, for box-TDI polyhedra, what total unimodularity is for box-TDI systems.
Indeed, Chervet et al.~\cite[Corollary~8]{cgr} proved the counterpart of the theorem of Hoffman and Kruskal: a rational matrix $A$ is TE if and only if the polyhedron $\{x:Ax\le b\}$ is box-TDI for every rational $b$.
However, while total unimodularity provides a sufficient condition for strongly polynomial-time solvability of integer programs, the same does not hold for polyhedra described by totally equimodular matrices: integer programming with a TE constraint matrix is \NP-hard, as proved by Chervet et al.~\cite{hardbox} through a reduction from the maximum stable set problem.
On the polyhedral side, Lancini and Pisanu~\cite{esp} proved that, for box-TDI polytopes, other properties related to total unimodularity, such as the integer decomposition and ESP properties, are incomparable even when the polytopes are defined by TE matrices.

Chervet et al.~\cite[Open Problem~1]{cgr} asked whether TE matrices can be recognized in polynomial time.
For full row-rank TE matrices, Chervet, Grappe and Vall\'ee~\cite{cgv} proved a decomposition theorem on the set of rows.
Among the families of rows provided by this decomposition, the square thick te-interlaces have been characterized by Choi and Vall\'ee~\cite{cv}, through their classification of the complement minimally non-TU matrices.
Still for full row-rank matrices, a recent work of Grappe and Vall\'ee~\cite[Theorem~1.1]{gv} gives a polynomial recognition algorithm.
For general $A$, this algorithm could be run on each row basis, but the number of row bases may be exponential.

Grappe and Vall\'ee verify a candidate row decomposition by means of polarity.
The graph criterion presented here provides a different test that does not depend on the row-rank of the matrix but on the existence of a TE signing.

\paragraph{Contributions.}

We prove that a matrix $B\in\signs^{m\times n}$ is TE if and only if neither the associated signed bipartite graph $G(B)$ nor any of its pivot graphs contains an Eulerian obstruction (Theorem~\ref{th:graph}).
Briefly, the pivot graph at an edge of $G(B)$ encodes the negative four-cycles through that edge whose two vertices associated with the rows of $B$ have the same neighbors.
If $G(B)$ contains no Eulerian obstruction, only two minimally non-TE matrices of sizes $4\times5$ and $6\times7$ can occur as submatrices of $B$, up to permutations and sign changes of rows and columns.
They can be detected by looking for two fixed induced subgraphs in the pivot graphs (Theorems~\ref{th:minimal} and~\ref{th:graph}).

This characterization parallels Padberg's graph formulation~\cite{padberg} of Camion's criterion~\cite{camion}, according to which $B$ is TU if and only if $G(B)$ contains no induced Eulerian subgraph of weighted length $2$ modulo~$4$.
However, several non-TU structures here are allowed; for instance, the all-positive six-cycle is such a subgraph, yet the associated matrix is TE.

We also prove that, given a TE signing of a matrix $B$, i.e., any TE matrix obtained by changing the signs of some entries of $B$, we can decide in polynomial time whether $B$ is TE, regardless of its rank (Theorem~\ref{th:reference}).
When only the existence of a TE signing is known, we construct one in polynomial time (Theorem~\ref{th:candidate}).
Consequently, deciding whether this promise holds is polynomial-time equivalent to unrestricted TE recognition.

Finally, we also characterize symmetric TE matrices in terms of signed graphs and provide a polynomial-time algorithm for their recognition (Section~\ref{sec:symmetric}).

\section{Preliminaries}\label{sec:prelim}

By definition of TE, applied to a single row, the nonzero entries of each row of a TE matrix have the same absolute value.
Therefore, throughout the article, we assume without loss of generality that the entries of any TE matrix take values in $\{0,\pm1\}$.

\paragraph{Matrices.}\label{sec:matrices}
For a positive integer $k$, let $[k]$ denote the set $\{1,\ldots,k\}$ and $I_k$ the identity matrix of order $k$.
If $B$ is an $m\times n$ matrix, then we denote by $B[I,J]$ the submatrix on rows $I\subseteq [m]$ and columns $J\subseteq [n]$, and by $B[I,:]$ the submatrix on rows $I$ and all columns.
A matrix of full row-rank is \emph{equimodular} if all its nonzero maximal minors have the same absolute value, called its \emph{equideterminant}.
A matrix is \emph{minimally non-TE} if it is not TE and every proper submatrix is TE.
Similarly, we define \emph{minimally non-TU} (MNTU).
An MNTU matrix is square and nonsingular~\cite[Theorem~6.6]{cornuejols:2001}.
Moreover, for an MNTU matrix $S$ with entries in $\signs$, $|\det S|=2$, each row and column has an even number of nonzero entries, and all entries of $S^{-1}$ are $\pm\tfrac12$~\cite{camion}.
Both TU and TE are preserved under taking submatrices, forming direct sums, adding zero rows or columns and duplicating rows or columns up to sign.

The \emph{support} of a matrix, row or column is the set of its nonzero entries.
We denote by $|B|$ the matrix obtained from $B$ by replacing each entry with its absolute value.
Any matrix $A\in\signs^{m\times n}$ such that $|A|=|B|$ is a \emph{signing of $B$}.
A \emph{TE signing} of $B$ is a TE matrix
$B_0$ that is also a signing of $B$.
Two matrices are \emph{equivalent} if they agree up to permutations and sign changes of rows and columns; both TU and TE are invariant under equivalence.

\paragraph{Signed graphs.}\label{sec:graphs}
A \emph{signed graph} $G$ has a sign $w_e\in\{1,-1\}$ on each edge.
We allow at most one edge for each pair of vertices and one loop per vertex.
An unsigned graph has all signs positive.
The \emph{weighted length} of an edge set $F$ is $w(F)=\sum_{e\in F}w_e$.
A cycle $Z$ is \emph{positive} if the product of its edge signs is $+1$ and \emph{negative} if it is $-1$.
Suppose that $Z$ has length $2k$ for some positive integer $k$ and contains $q$ negative edges.
Then, $w(E(Z))=2(k-q)$ and $\prod_{e\in E(Z)}w_e=(-1)^q$.
In particular, $w(E(Z))$ is divisible by four if and only if $k$ and $q$ have the same parity, that is, if and only if $(-1)^q=(-1)^k$.
\emph{Switching} at a vertex reverses the signs of its incident nonloop edges and preserves its loop sign.

For $B\in\signs^{m\times n}$, let $G(B)$ denote the signed bipartite graph with vertex classes $R=\{r_i:i\in[m]\}$ and $C=\{c_j:j\in[n]\}$, disjoint copies of the row and column index sets.
The edge $r_ic_j$ exists if and only if $b_{ij}\ne0$, in which case its sign is $b_{ij}$.
Thus, zero rows and zero columns of $B$ correspond to isolated vertices in $R$ and in $C$, respectively.
For $G=G(B)$, let $G[I,J]$ denote the subgraph induced by $R_I=\{r_i:i\in I\}$ and $C_J=\{c_j:j\in J\}$, which is the graph of $B[I,J]$.
The \emph{adjacency matrix} of a signed graph $G$ on $V$ is the symmetric matrix $A(G)$ indexed by $V$ whose $(u,v)$ entry is the sign of $uv$ if this edge exists, and zero otherwise.
A loop contributes its sign once, on the diagonal.
Two nonadjacent vertices having the same neighbors are \emph{false twins}.

\paragraph{Eulerian subgraphs.}\label{sec:eulerian}
A subgraph is \emph{Eulerian} if all its degrees are even (note that this subgraph is not necessarily connected).
An induced Eulerian subgraph of weighted length $2$ modulo~$4$ is called a \emph{non-TU Eulerian subgraph}.
It is \emph{minimal} if it contains no proper induced non-TU Eulerian subgraph.
By~\cite{camion,padberg}, $G[I,J]$ is a minimal non-TU Eulerian subgraph exactly when $B[I,J]$ is MNTU.
An \emph{Eulerian obstruction} in $G(B)$ is the subgraph induced by a minimal non-TU Eulerian subgraph $H$ and a vertex $c_k\in C\setminus V(H)$ with an odd number of neighbors in $H$.
Equivalently, $c_k$ has odd degree in the subgraph induced by $V(H)\cup\{c_k\}$.
The absence of Eulerian obstructions in $G(B)$ is equivalent to the following condition on $B=\{b_{rs}\}_{r\in[m],s\in[n]}$.
\begin{equation}\label{eq:parity-col}{\small
 |\{i\in I:b_{ik}\ne0\}|\equiv0\pmod2
 \quad\text{for every MNTU } B[I,J]\text{ and }k\in[n]\setminus J .}
\end{equation}

\paragraph{Independent TE row sets.}\label{sec:bricks}

Throughout the article, we leverage the row decomposition of Chervet, Grappe and Vall\'ee~\cite{cgv}. The following definitions concern linearly independent sets of rows in $\signs^n$, identified with the matrices they form.
A set of rows is a \emph{tu-set} if it is TU.
A \emph{te-lace} is TE but not TU, and every proper subset of its rows is TU.
A \emph{te-interlace} is TE but not TU, and every pair of its rows is a te-lace.
Note that a square te-lace is MNTU.
Indeed, all minors of smaller order use a proper subset of the rows.
By~\cite[Lemma~3.15]{cgv}, two independent rows form a te-lace if and only if they have the same support.
Hence, the rows of a nonsingular TE matrix of order at least two with entries in $\{\pm1\}$ always form a te-interlace.

A te-interlace of $r$ rows is \emph{thin} if its equideterminant is $2^{r-1}$, and \emph{thick} if it is $2^r$.
No other value occurs. In both cases, every nonempty proper subset of $t$ rows has equideterminant $2^{t-1}$~\cite[Lemma~3.9 and Remark~3.36]{cgv}.
In a thick te-interlace, each nonzero column agrees up to sign with a column of any nonsingular submatrix of order $r$~\cite[Corollary~3.34]{cgv}.
By~\cite[Theorem~3.8]{cgv}, every independent TE row set decomposes into a tu-set, te-laces and te-interlaces.
In this decomposition, a selection of rows is TU whenever it omits at least one row of each te-lace and takes at most one row of each te-interlace.
Te-laces of size two are counted as thin te-interlaces.
If the decomposition has $k$ te-laces, and its thin and thick te-interlaces have sizes $s_i$ and $t_j$, respectively, then the equideterminant of the row set is
\begin{equation}\label{eq:equideterminant}
  2^{\,k+\sum_i(s_i-1)+\sum_j t_j}
\end{equation}
by~\cite[Corollary~3.11]{cgv}.

For $r\in\{4,6\}$ set $q=r-1$.
Let $P_q$ be the cyclic permutation matrix with ones at $(i,i+1)$ for $i\in[q]$, indices being taken modulo~$q$. Throughout, $\one$ denotes the all-ones vector of appropriate dimension.
By Choi and Vall\'ee~\cite[Corollary~1.2]{cv}, a nonsingular matrix whose rows form a thick te-interlace is equivalent to one of the matrices
\begin{equation}\label{eq:Hr}
 H_r=\begin{bmatrix}1&\one\tr\\ \one&\one\one\tr-2(I_q+P_q)\end{bmatrix}.
\end{equation}
We index the rows of $H_r$ by $r_0,\ldots,r_q$ and its columns by $c_0,\ldots,c_q$.

\section{The graph characterization}\label{sec:general}

For $r\in\{4,6\}$, let $q=r-1$. For $i\in[q]$, let $u_i\in\{\pm1\}^r$ be indexed by $r_0,\ldots,r_q$,
with its only negative entry at $r_i$. Set $F_r=[H_r\colsep u_q]$, with last column indexed by $c_r$.
\begin{equation}\label{eq:Fr}
  F_4=\,\exceptionmatrix{4}{0}
  \qquad\qquad
  F_6=\,\exceptionmatrix{6}{0}
\end{equation}

\begin{theorem}\label{th:minimal}
A matrix $B\in\signs^{m\times n}$ is minimally non-TE if and only if it is equivalent to
\begin{enumerate}
\renewcommand{\theenumi}{(\roman{enumi})}
\renewcommand{\labelenumi}{\theenumi}
\item\label{it:minimal-mntu}
$[S\colsep a]$, where $S$ is MNTU, $a$ has an odd number of nonzero entries, and deleting any one row of $[S\colsep a]$ gives a TU matrix, or
\item\label{it:minimal-exceptions}
$F_4$ or $F_6$.
\end{enumerate}
Moreover, each matrix on the list has size $r\times(r+1)$ and its transpose is TE. Its $r+1$ maximal minors are nonzero, and one has twice the absolute value of each of the others.
\end{theorem}

In Theorem~\ref{th:minimal}~\textit{\ref{it:minimal-mntu}}, $G([S\colsep a])$ is an Eulerian obstruction:
$G(S)$ is a minimal non-TU Eulerian subgraph, and the vertex of $C$
corresponding to $a$ has an odd number of neighbors in it.
By contrast, the two graphs in~\textit{\ref{it:minimal-exceptions}} are complete bipartite. Hence, they contain no Eulerian obstruction.

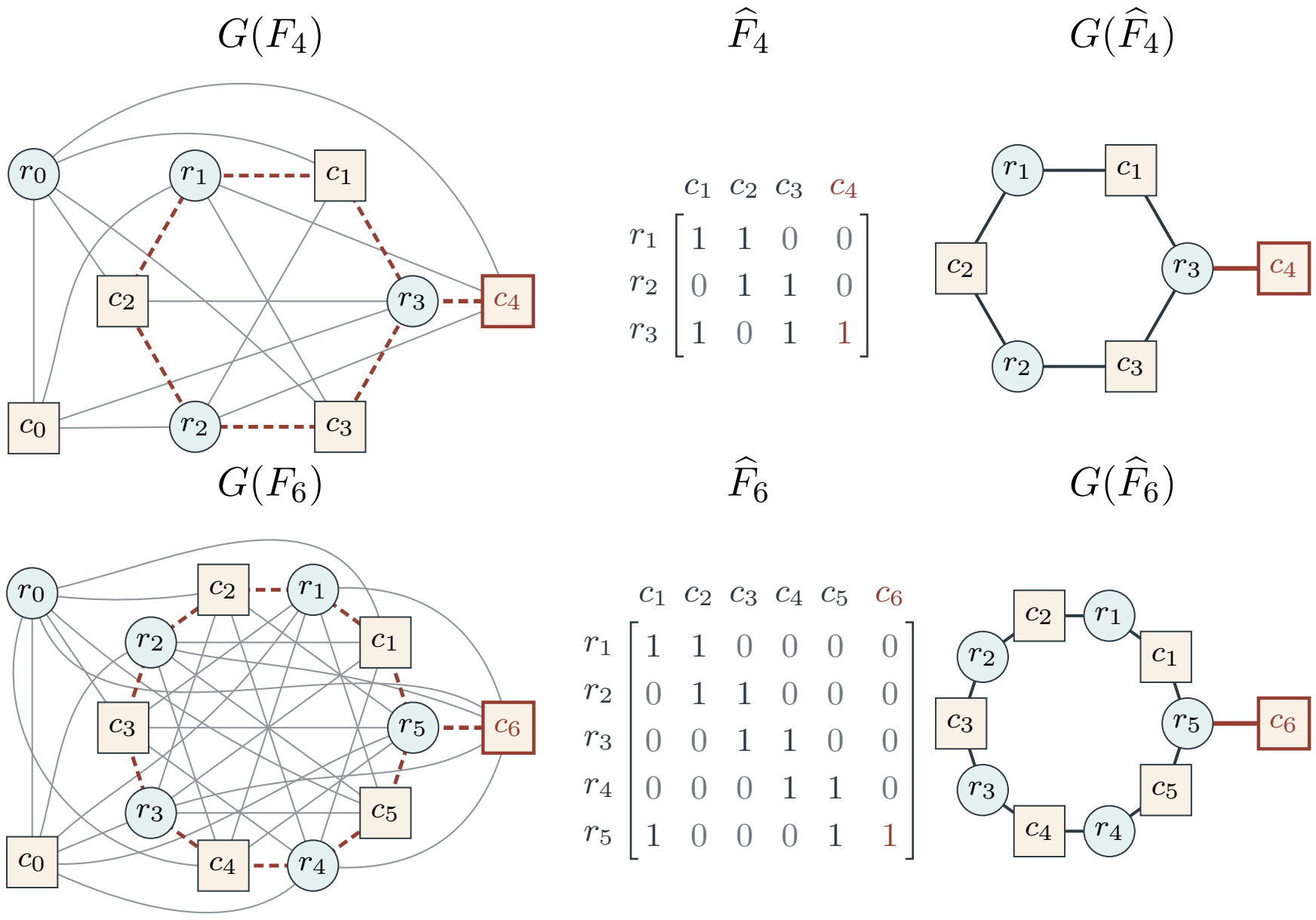
\begin{figure}[!htbp]
\centering
\newcommand{\exceptiongraph}[2]{%
  \begin{tikzpicture}[baseline=(current bounding box.center),font=\scriptsize,
      every node/.style={minimum size=4.8mm,inner sep=0pt},
      aux positive/.style={draw=graphink!53,line width=.43pt}]
    \pgfmathtruncatemacro{\lastrow}{#1-1}
    \ifnum#2=0
      \def\rad{1.37}
      \def\outerx{2.27}
      \tikzset{cycle edge/.style={negative edge,line width=1.02pt},
               last edge/.style={negative edge,line width=1.16pt}}
    \else
      \def\rad{1.07}
      \def\outerx{1.98}
      \tikzset{cycle edge/.style={draw=graphink,line width=.82pt},
               last edge/.style={draw=graphneg,line width=1.25pt}}
    \fi
    \foreach \i in {1,...,\lastrow}{
      \coordinate (r\i) at ({360*\i/\lastrow}:\rad);
      \coordinate (c\i) at ({180*(2*\i-1)/\lastrow}:\rad);
    }
    \coordinate (c#1) at (\outerx,0);
    \ifnum#2=0
      \ifnum#1=4
        \coordinate (r0) at (-2.21,1.20);
        \coordinate (c0) at (-2.21,-1.20);
        \draw[aux positive] (r0)--(c0);
        \draw[aux positive] (r0) .. controls (-1.24,1.72) and (-0.28,1.71) .. (c1);
        \draw[aux positive] (r0)--(c2);
        \draw[aux positive] (r0) .. controls (-1.16,0.51) and (-0.19,-0.28) .. (c3);
        \draw[aux positive] (r0) .. controls (-.67,2.72) and (1.60,2.15) .. (c4);
        \draw[aux positive] (c0) .. controls (-1.79,-0.09) and (-2.09,0.60) .. (r1);
        \draw[aux positive] (c0)--(r2);
        \draw[aux positive] (c0)--(r3);
        \draw[aux positive] (r1)--(c4);
        \draw[aux positive] (r2)--(c4);
      \else
        \coordinate (r0) at (-2.23,1.27);
        \coordinate (c0) at (-2.23,-1.27);
        \draw[aux positive] (r0)--(c0);
        \draw[aux positive] (r0) .. controls (-1.02,1.48) and (0.77,2.52) .. (c1);
        \draw[aux positive] (r0) .. controls (-1.63,1.18) and (-1.02,1.19) .. (c2);
        \draw[aux positive] (r0)--(c3);
        \draw[aux positive] (r0) .. controls (-2.84,0.05) and (-1.80,-1.39) .. (c4);
        \draw[aux positive] (r0) .. controls (-1.25,0.36) and (-0.14,-0.33) .. (c5);
        \draw[aux positive] (r0) .. controls (-1.81,-0.62) and (1.14,1.14) .. (c6);
        \draw[aux positive] (c0) .. controls (-1.47,-0.44) and (-0.74,-0.41) .. (r1);
        \draw[aux positive] (c0) .. controls (-1.95,-0.51) and (-2.05,0.50) .. (r2);
        \draw[aux positive] (c0)--(r3);
        \draw[aux positive] (c0) .. controls (-1.16,-1.80) and (-0.11,-1.99) .. (r4);
        \draw[aux positive] (c0) .. controls (-0.92,-1.44) and (0.19,-0.37) .. (r5);
        \draw[aux positive] (r1) .. controls (1.43,1.42) and (2.05,0.99) .. (c6);
        \draw[aux positive] (r2) .. controls (-0.47,0.55) and (0.77,0.68) .. (c6);
        \draw[aux positive] (r3) .. controls (0.65,-0.22) and (1.34,-0.69) .. (c6);
        \draw[aux positive] (r4) .. controls (1.43,-1.42) and (2.05,-0.99) .. (c6);
      \fi
      \foreach \i in {1,...,\lastrow}{
        \pgfmathtruncatemacro{\nextcol}{mod(\i,\lastrow)+1}
        \foreach \j in {1,...,\lastrow}{
          \ifnum\j=\i\else\ifnum\j=\nextcol\else
            \draw[aux positive] (r\i)--(c\j);
          \fi\fi
        }
      }
    \fi
    \foreach \i in {1,...,\lastrow}{
      \pgfmathtruncatemacro{\nextcol}{mod(\i,\lastrow)+1}
      \draw[cycle edge] (c\i)--(r\i)--(c\nextcol);
    }
    \draw[last edge] (r\lastrow)--(c#1);
    \foreach \i in {#2,...,\lastrow}{
      \node[row mark,minimum size=4.8mm] at (r\i) {$r_{\i}$};
      \node[column mark,minimum size=4.8mm] at (c\i) {$c_{\i}$};
    }
    \node[column mark,minimum size=4.8mm,draw=graphneg,
          text=graphneg,line width=.9pt] at (c#1) {$c_{#1}$};
    \ifnum#2=0
      \pgfresetboundingbox
      \ifnum#1=4
        \path[use as bounding box] (-2.47,-1.47) rectangle (2.53,2.09);
      \else
        \path[use as bounding box] (-2.48,-1.80) rectangle (2.53,1.88);
      \fi
    \fi
  \end{tikzpicture}%
}
\resizebox{.715\linewidth}{!}{%
  \begin{tabular}{@{}c@{\hspace{4.5mm}}c@{\hspace{2mm}}c@{}}
    $G(F_4)$ & $\widehat F_4$ & $G(\widehat F_4)$ \\[1.7mm]
    \exceptiongraph{4}{0} &
    \exceptionmatrix{4}{1} & \exceptiongraph{4}{1} \\[6.1mm]
    $G(F_6)$ & $\widehat F_6$ & $G(\widehat F_6)$ \\[1.7mm]
    \exceptiongraph{6}{0} &
    \exceptionmatrix{6}{1} & \exceptiongraph{6}{1}
  \end{tabular}%
}
\caption{The pivot graphs of $F_4$ and $F_6$ at $r_0c_0$ and their matrices.
In $G(F_r)$, solid edges are positive and dashed edges are negative.
Since row~$r_0$ and column~$c_0$ of $F_r$ consist of ones, no switching
is needed. Deleting them and replacing $+1$ by $0$ and $-1$ by $1$
gives $\widehat F_r$.
The ones in $\widehat F_r$ correspond to the dashed edges of $G(F_r)$.}
\label{fig:exceptions}
\end{figure}

For $F_4$ and $F_6$ as displayed in~\eqref{eq:Fr} (see also $G(F_4)$ and
$G(F_6)$ in Figure~\ref{fig:exceptions}), the negative edges form a cycle
with a single pendant edge, which is the shape of an Eulerian obstruction.
As $G(F_r)$ is complete bipartite, this subgraph is not induced, and no
submatrix of $F_r$ yields it.
It can, however, be read off the four-cycles through $r_0c_0$, as we explain below.

Consider an edge $r_ic_j$ of $G(B)$.
The vertices of $R$ with the same neighborhood as $r_i$,
together with their common neighbors, induce a complete
bipartite graph.
Within this graph, the edges incident to $r_i$ or $c_j$
form a spanning tree.
By switching at vertices, we may therefore assume that
all edges of this tree are positive.
From the resulting signed complete bipartite graph, delete
$r_i$ and $c_j$ and retain only the negative edges,
changing their signs.
The resulting unsigned graph is the \emph{pivot graph
at $r_ic_j$}.
An edge $r_hc_k$ belongs to the pivot graph precisely when the four-cycle
$r_ic_jr_hc_kr_i$ is negative, so the construction is invariant
under switching.
Let $D^{ij}$ be the $0,1$ matrix of this graph, with the original indices.
Pivoting at $(i,j)$ in the switched submatrix of $B$ leaves $-2D^{ij}$ outside row~$i$ and column~$j$.
For $r\in\{4,6\}$, we write $\widehat F_r$ for the matrix $D^{00}$ of $F_r$.

Figure~\ref{fig:exceptions} shows the pivot graph $G(\widehat F_r)$ of $F_r$ at $r_0c_0$.
Deleting $c_r$ leaves an all-positive cycle of length $2(r-1)\in\{6,10\}$,
hence a minimal non-TU Eulerian subgraph. Since $c_r$ has just one
neighbor on this cycle, $G(\widehat F_r)$ is an Eulerian obstruction.

\begin{theorem}\label{th:graph}
Let $B\in\signs^{m\times n}$. The following are equivalent.
\begin{enumerate}
\renewcommand{\theenumi}{(\roman{enumi})}
\renewcommand{\labelenumi}{\theenumi}
\item\label{it:graph-te}
$B$ is TE.
\item\label{it:graph-matrices}
$G(B)$ contains no Eulerian obstruction and $B$ contains no submatrix equivalent to $F_4$ or $F_6$.
\item\label{it:graph-pivot}
Neither $G(B)$ nor any of its pivot graphs contains an Eulerian obstruction.
\end{enumerate}
Moreover, if $B$ has no zero entries, then $G(B)$ contains no Eulerian obstruction.
\end{theorem}

Condition~\textit{\ref{it:graph-pivot}} can be weakened: all Eulerian obstructions must be excluded in $G(B)$,
but in the pivot graphs only the two of Figure~\ref{fig:exceptions}.
Each of these two consists of an induced cycle of length six or ten together with a single pendant
edge, whose pendant vertex lies in $C$.

If $B$ is a $0,1$ matrix, every pivot graph is edgeless.
Thus, by~\textit{\ref{it:graph-pivot}}, $B$ is TE if and only if $G(B)$ contains no Eulerian obstruction.

\begin{figure}[!htbp]
\centering
\begin{tikzpicture}[manuscript graph]
  \foreach \shift/\panel in {0/0,3.8/1,7.6/2}{
    \begin{scope}[xshift=\shift cm,name prefix=cycle\panel-]
      \node[row mark] (r1) at (.43,.76) {$r_1$};
      \node[column mark] (c1) at (.88,0) {$c_1$};
      \node[row mark] (r2) at (.43,-.76) {$r_2$};
      \node[column mark] (c2) at (-.43,-.76) {$c_2$};
      \node[row mark] (r3) at (-.88,0) {$r_3$};
      \node[column mark] (c3) at (-.43,.76) {$c_3$};
      \draw (r1)--(c1)--(r2)--(c2)--(r3)--(c3)--(r1);
      \ifnum\panel=0
        \node[panel label] at (0,-1.47) {(a) $C_6$};
      \fi
      \ifnum\panel=1
        \node[column mark] (c4) at (1.72,.76) {$c_4$};
        \draw[line width=1.2pt] (r1)--(c4);
        \node[panel label] at (.38,-1.47) {(b) One pendant};
      \fi
      \ifnum\panel=2
        \node[column mark] (c4) at (1.80,0) {$c_4$};
        \draw[negative edge] (r1)--(c4)--(r2);
        \node[panel label] at (.38,-1.47) {(c) A false twin};
      \fi
    \end{scope}
  }
\end{tikzpicture}
\caption{(a) A minimal non-TU Eulerian subgraph. (b) The single neighbor of $c_4$ on the cycle gives an Eulerian obstruction. (c) $c_4$ is a false twin of $c_1$ since they have the same neighbors. Here the signs on corresponding edges are opposite. Dashed edges are negative. Circles are vertices of $R$, squares of $C$.}
\label{fig:cycle-extensions}
\end{figure}
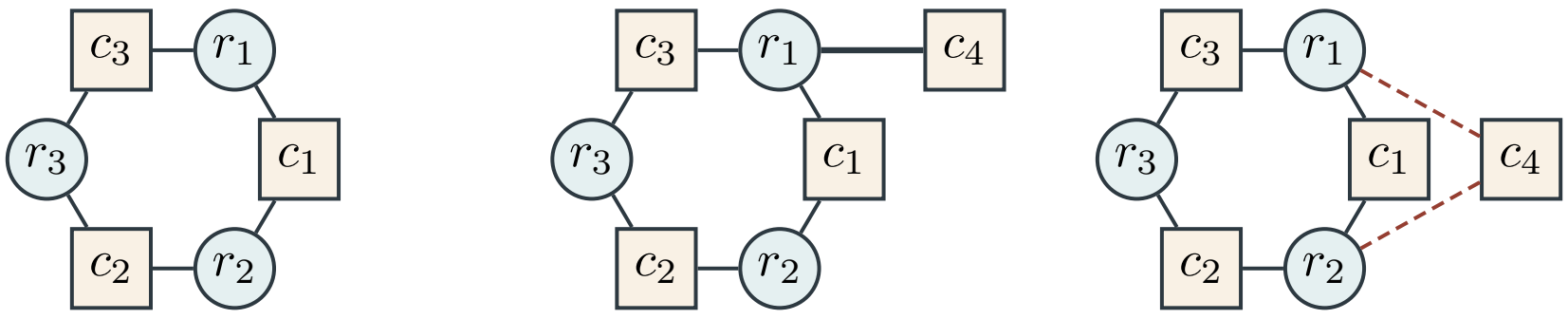

\paragraph{An example of an Eulerian obstruction.} Let $S$ be MNTU and let $a$ have an odd number of nonzero entries.
Then, $[S\colsep a]$ is not TE by Theorem~\ref{th:graph}~\textit{\ref{it:graph-matrices}}.
By Theorem~\ref{th:minimal}~\textit{\ref{it:minimal-mntu}}, it is minimally non-TE exactly when
deleting any one row gives a TU matrix.
The row-deletion condition cannot be dropped.
Let $S$ consist of the first three columns of Figure~\ref{fig:cycle-extensions}(b), and append $a=(1,-1,1)\tr$.
On the first two rows, column~$1$ and $a$ give a minor of absolute value two, whereas columns~$1$ and~$2$ give one of absolute value one.
A proper row submatrix is thus already non-TE.

Figure~\ref{fig:cycle-extensions} shows how the extra column $a$ affects a six-cycle.
The matrix associated with the graph in panel~(b) is
\[\begin{bmatrix}
  1&0&1&1\\1&1&0&0\\0&1&1&0
\end{bmatrix}.\]
Its first three columns give the matrix associated with the cycle in panel~(a), with determinant $2$.
Replacing the first column by the fourth one gives determinant $1$, and deleting any one row gives a TU matrix.
Panel~(c) shows another extension of the same cycle.
Here the fourth column is the negative of the first column, so duplication preserves TE.

\paragraph{Eulerian obstruction and minimally non-TU Eulerian subgraphs.} Figure~\ref{fig:chorded} shows why testing induced cycles alone
does not suffice to detect Eulerian obstructions.
Deleting $a$ leaves the graph of Akbari and
Kirkland~\cite[Figure~2]{ak}, consisting of three four-cycles
$uc_i r_i vu$, $i=1,2,3$, sharing the edge $uv$.
Their union is Eulerian and has $1+3\cdot3=10$ edges.
Yet every induced cycle of the full graph has length four.
Indeed, deleting $u$ and $v$ leaves a forest, and any cycle of
length at least six through either vertex has a chord.

Since every MNTU $0,1$ matrix of order at most three is the
matrix of a six-cycle, every submatrix with at most three rows
or at most three columns is TU.
Thus, the first four columns form an MNTU matrix, and deleting
any row of the full matrix gives a TU matrix.
Since $a$ has three neighbors, the displayed matrix is minimally
non-TE by Theorem~\ref{th:minimal}~\textit{\ref{it:minimal-mntu}}.

\begin{figure}[!htbp]
\centering
\begin{tikzpicture}[manuscript graph]
  \node[row mark] (u) at (-2.35,0) {$u$};
  \node[column mark] (v) at (2.35,0) {$v$};
  \foreach \i/\y in {1/1.76,2/.48,3/-.84}{
    \node[column mark] (c\i) at (-.97,\y) {$c_{\i}$};
    \node[row mark] (r\i) at (.97,\y) {$r_{\i}$};
    \draw (u)--(c\i)--(r\i)--(v);
  }
  \draw (u)--(v);

  \node[column mark,draw=graphneg,text=graphneg,
        line width=1.2pt] (a) at (-.10,1.14) {$a$};

  \draw[draw=graphneg,line width=1.4pt]
    (u) .. controls (-1.71,.62) and (-.84,1.17) .. (a);
  \draw[draw=graphneg,line width=1.4pt]
    (r1)--(a)--(r2);

    \node at (5.54,.46) {$\bordermatrix{
        & v & c_1 & c_2 & c_3 & \textcolor{graphneg}{a} \cr
    u   & 1 & 1   & 1   & 1   & \textcolor{graphneg}{1} \cr
    r_1 & 1 & 1   & 0   & 0   & \textcolor{graphneg}{1} \cr
    r_2 & 1 & 0   & 1   & 0   & \textcolor{graphneg}{1} \cr
    r_3 & 1 & 0   & 0   & 1   & \textcolor{graphneg}{0} \cr
  }$};
\end{tikzpicture}
\caption{An Eulerian obstruction in which every induced cycle
has length four, and the corresponding minimally non-TE matrix.}
\label{fig:chorded}
\end{figure}

\subsection{Proofs of Theorems~\ref{th:minimal} and~\ref{th:graph}}\label{sec:proofs-general}

We first prove three lemmas, on which the proof of Theorem~\ref{th:minimal} rests.

\begin{lemma}\label{lem:exchange}
Let $B\in\signs^{m\times n}$ be a matrix that is not TE, and let
$I$ be an inclusion-minimal set of rows such that $B[I,:]$ is
not TE.
Then, $B[I,:]$ contains a nonsingular submatrix $S$ of order
$|I|$ and a further column $a$ satisfying the following properties.
\begin{enumerate}
\renewcommand{\theenumi}{(\roman{enumi})}
\renewcommand{\labelenumi}{\theenumi}
  \item\label{it:exchange-cofactors}
  All cofactors of $S$ are nonzero.
  \item\label{it:exchange-halves}
  Each entry of $S^{-1}a$ is $\pm\tfrac12$, and replacing any
  column of $S$ by $a$ halves the determinant's absolute value.
  \item\label{it:exchange-te}
  $S$ is TE and $|\det S|$ is a power of two.
\end{enumerate}
\end{lemma}

\begin{proof}
By the minimality of $I$, $B[I,:]$ has full row-rank and admits
two column bases whose determinants differ in absolute value.
As every nonzero entry of $B$ has absolute value one, we have $|I|\ge2$.
By the basis exchange property, the two bases are linked by a
sequence of single column exchanges, and at least one exchange
changes the absolute value of the determinant.
Thus, there exist two column bases $S$ and $S'$ with
$|\det S|>|\det S'|$ such that $S'$ is obtained from $S$ by
replacing its $j$th column with a further column $a$.
By Cramer's rule, $\lambda=S^{-1}a$ satisfies
$0<|\lambda_j|=|\det S'|/|\det S|<1$.

\smallskip
\noindent\textit{\ref{it:exchange-cofactors}}
Let $\gamma_{i\ell}$ and $\gamma'_{i\ell}$ denote the cofactors
of $S$ and $S'$, respectively.
Let $\ell\ne j$. Substituting $a=S\lambda$ in the determinant
that defines $\gamma'_{i\ell}$ and expanding by multilinearity, we obtain
\begin{equation}\label{eq:exchange}
  \gamma'_{i\ell}
  =\lambda_j\gamma_{i\ell}-\lambda_\ell\gamma_{ij}.
\end{equation}
Let $i\in I$. Since the rows of $B[I,:]$ are linearly independent,
the minimality of $I$ makes $B[I\setminus\{i\},:]$ equimodular.
For all $\ell$, the cofactors $\gamma_{i\ell}$ and
$\gamma'_{i\ell}$ are maximal minors of this matrix up to sign.
Hence, the nonzero ones all have the same absolute value.

Suppose that $\gamma_{ij}=0$ for some $i\in I$.
Since the cofactor matrix of $S$ is nonsingular, there exists
$\ell\ne j$ such that $\gamma_{i\ell}\ne0$.
Equation~\eqref{eq:exchange} then gives
$0<|\gamma'_{i\ell}|
  =|\lambda_j|\,|\gamma_{i\ell}|
  <|\gamma_{i\ell}|$,
contradicting the equimodularity of $B[I\setminus\{i\},:]$.
Hence, $\gamma_{ij}\ne0$ for every $i\in I$.

Fix now $\ell\ne j$. Dividing~\eqref{eq:exchange}
by $\gamma_{ij}$ gives
\begin{equation}\label{eq:exchange-ratios}
  \lambda_j\frac{\gamma_{i\ell}}{\gamma_{ij}}
  -\lambda_\ell
  =\frac{\gamma'_{i\ell}}{\gamma_{ij}}
  \in\signs
  \qquad\text{for every }i\in I.
\end{equation}
The ratios $\gamma_{i\ell}/\gamma_{ij}$ lie in $\signs$.
Since columns $j$ and $\ell$ of the cofactor matrix of $S$ are
linearly independent, these ratios take at least two distinct values.
If two of them differed by one, subtracting the corresponding
equalities would make $\lambda_j$ integral.
Therefore, the ratios take exactly the values $-1$ and $1$, and
all cofactors of $S$ are nonzero, $\ell\ne j$ being arbitrary.

\smallskip
\noindent\textit{\ref{it:exchange-halves}}
Substituting the two possible values of
$\gamma_{i\ell}/\gamma_{ij}$ into~\eqref{eq:exchange-ratios}
gives $\lambda_j+\lambda_\ell,\ \lambda_j-\lambda_\ell\in\signs$.
Together with $0<|\lambda_j|<1$, this implies
$|\lambda_j|=|\lambda_\ell|=\tfrac12$ for every $\ell\ne j$.
By Cramer's rule, replacing any column of $S$ by $a$
therefore halves the determinant's absolute value.

\smallskip
\noindent\textit{\ref{it:exchange-te}}
By the minimality of $I$, every proper row submatrix of $S$
is TE. Being square and nonsingular, $S$ is itself equimodular.
Thus, $S$ is TE, and~\eqref{eq:equideterminant} shows that
$|\det S|$ is a power of two.
\end{proof}

\begin{lemma}\label{lem:core}
The matrix $S$ of Lemma~\ref{lem:exchange} is either MNTU
or equivalent to $H_4$ or $H_6$.
\end{lemma}

\begin{proof}
By Lemma~\ref{lem:exchange}~\textit{\ref{it:exchange-te}}, $S$ is TE,
and so is $S\trinv$ by~\cite[Theorem~3.6]{cgv}.
All entries of $S\trinv$ are nonzero by
Lemma~\ref{lem:exchange}~\textit{\ref{it:exchange-cofactors}}.
Normalizing its rows gives a TE matrix $T=\Delta S\trinv$ with
entries in $\{\pm1\}$, where $\Delta$ is positive diagonal.

The rows of $T$ form a te-interlace.
Since the nonzero minors of $T$ of any given order agree in absolute
value, the rows of $T\tr$ form a te-interlace of the same type.
By~\cite[Corollary~3.38]{cgv} applied to $T\tr$, the rows of
$2T\trinv$ form a te-lace in the thin case, whereas those of
$4T\trinv$ form a thick te-interlace in the thick case.

Since $T\trinv=\Delta^{-1}S$, the resulting matrix in either case
is obtained from $S$ by positive row scaling. Both matrices have
entries in $\signs$ and no zero rows, so they coincide.
In the first case, $S$ is a square te-lace and hence MNTU.
In the second, $S$ is equivalent to $H_4$ or $H_6$
by Choi and Vall\'ee~\cite[Corollary~1.2]{cv}.
\end{proof}

\begin{lemma}\label{lem:signed}
Let $S$ and $a$ be as in Lemma~\ref{lem:exchange}.
If $S$ is equivalent to $H_r$ for some $r\in\{4,6\}$,
then $[S\colsep a]$ is equivalent to $F_r$.
\end{lemma}

\begin{proof}
We may assume that $S=H_r$, since applying the same row
permutations and sign changes to $a$ and $S$ and permuting
or changing the signs of the columns of $S$ preserves the
absolute values of the entries of $S^{-1}a$ up to permutation.
Then, by Lemma~\ref{lem:exchange}~\textit{\ref{it:exchange-halves}},
each entry of $\lambda=H_r^{-1}a$ is $\pm\tfrac12$.
Writing $a_i$ and $\lambda_i$ for the entries indexed by $r_i$
and $c_i$, respectively, we obtain from $a=H_r\lambda$
and~\eqref{eq:Hr}
\[
  a_0=\sum_{i=0}^q\lambda_i,
  \qquad
  a_i=a_0-2(\lambda_i+\lambda_{i+1})
  \quad\text{for all }i\in[q],
\]
where $\lambda_{q+1}=\lambda_1$.
Since $\lambda_i+\lambda_{i+1}\in\signs$, all entries of $a$
have the same parity.
As $a\ne0$, we have $a\in\{\pm1\}^r$ and, up to changing
the sign of $a$, we may assume that $a_0=1$.
Hence, the number of negative entries of $a$ is
\[
  \sum_{i=1}^q\frac{1-a_i}{2}
  =\sum_{i=1}^q(\lambda_i+\lambda_{i+1})
  =2\sum_{i=1}^q\lambda_i
  =2(1-\lambda_0)\in\{1,3\}.
\]
Simultaneously permuting $r_1,\ldots,r_q$ and $c_1,\ldots,c_q$
by the same cyclic shift preserves $H_r$.
Thus, if $a$ has a single negative entry, say $a=u_i$, a suitable shift maps
$a$ to $u_q$, giving $F_r$.

Suppose now that $a$ has three negative entries.
When $q=3$, they are the entries in rows $r_1,r_2,r_3$.
When $q=5$, we have $\lambda_0=-\tfrac12$ and
$\sum_{i=1}^5\lambda_i=\tfrac32$; hence, exactly one of
$\lambda_1,\ldots,\lambda_5$ is negative, and up to a cyclic
shift we may assume that it is $\lambda_5$.
By the above equalities, the negative entries of $a$ are
then again those in rows $r_1,r_2,r_3$.

In both cases, we change the signs of rows $r_1$ and $r_2$ and,
if $r=6$, we also interchange rows $r_0$ and $r_4$, and rows
$r_3$ and $r_5$.
The effect on $a$ is to map it to $u_q$. On $H_r$, these
operations interchange columns $c_0$ and $c_2$, and columns
$c_1$ and $c_3$; for $r=6$, they also change the signs of
columns $c_4$ and $c_5$.
Undoing these column operations yields $F_r$.
\end{proof}

\begin{proof}[Proof of Theorem~\ref{th:minimal}]
Given a square matrix $S$ of order $r$ and a column
$a\in\signs^r$, we denote by $S_j(a)$ the matrix obtained
from $S$ by replacing its $j$th column with $a$.

If $S$ is MNTU, then $\det S=\pm2$ and every entry of $S^{-1}$
is $\pm\tfrac12$~\cite{camion}, so all cofactors of $S$ are $\pm1$.
Expanding along the $j$th column then gives
\begin{equation}\label{eq:mntu-parity}
  \det S_j(a)\equiv\sum_{i=1}^r|a_i|\pmod 2
  \quad\text{for all }j\in[r].
\end{equation}

\smallskip
\noindent$(\Rightarrow)$
Suppose that $B$ is a minimally non-TE matrix with $r$ rows.
Since every proper row submatrix of $B$ is TE,
Lemma~\ref{lem:exchange} applies with $I=[r]$.
Let $S$ and $a$ be as in that lemma. By part~\textit{\ref{it:exchange-halves}},
$|\det S_j(a)|=|\det S|/2$ for every $j\in[r]$.
Thus, $[S\colsep a]$ is not equimodular and hence not TE.
By minimality, $B=[S\colsep a]$ up to a column permutation.

Lemma~\ref{lem:core} leaves two cases: $S$ is MNTU, or $S$ is
equivalent to $H_r$ for some $r\in\{4,6\}$.

Suppose first that $S$ is MNTU.
Then, $|\det S|=2$ and $|\det S_j(a)|=1$ for every $j\in[r]$.
By~\eqref{eq:mntu-parity}, the number of nonzero entries
of $a$ is odd.

To establish~\textit{\ref{it:minimal-mntu}}, it remains to show that deleting any
row of $B$ gives a TU matrix.
Consider any proper subset of the rows of $B$.
The corresponding rows of $S$ are linearly independent
and form a TU matrix, so they admit a maximal minor
equal to $\pm1$.
By the minimality of $B$, the chosen rows of $B$ form
an equimodular matrix, and hence all their maximal minors
belong to $\signs$.
Thus, every minor of $B$ of order less than $r$ belongs
to $\signs$, as required.

Suppose now that $S$ is equivalent to $H_r$ for some
$r\in\{4,6\}$.
By Lemma~\ref{lem:signed}, $B$ is equivalent to $F_r$,
which establishes~\textit{\ref{it:minimal-exceptions}}. This proves necessity.

\smallskip
\noindent$(\Leftarrow)$
Let us show that each matrix of the list is minimally non-TE.
An $r\times(r+1)$ matrix that is not TE is minimally non-TE as
soon as, for each $k<r$, all its nonzero minors of order $k$
have the same absolute value.
Indeed, two nonzero minors on the same rows with different
absolute values would then have order $r$, so that together they
use all $r+1$ columns, and no proper submatrix contains both.

First consider a matrix $[S\colsep a]$ as in~\textit{\ref{it:minimal-mntu}}.
By~\eqref{eq:mntu-parity}, every maximal minor involving
$a$ is odd, whereas $\det S=\pm2$.
Hence, $[S\colsep a]$ is not TE.
Moreover, every minor of order less than $r$ belongs
to $\signs$ by the row-deletion hypothesis in~\textit{\ref{it:minimal-mntu}}.

We now turn to the matrices $F_r$ of~\textit{\ref{it:minimal-exceptions}}.
Let $q=r-1$, and let $h_0,\ldots,h_q$ be the columns of $H_r$.
By~\eqref{eq:Hr}, we have
\begin{equation}\label{eq:exceptional-column}
  2u_q=h_0+\sum_{i=1}^q(-1)^{i+1}h_i.
\end{equation}
Every entry of $H_r^{-1}u_q$ is therefore $\pm\tfrac12$.
By Cramer's rule, as in the proof of Lemma~\ref{lem:exchange}~\textit{\ref{it:exchange-halves}},
replacing any column of $H_r$ by $u_q$ halves the absolute value
of the determinant, and $F_r$ is not TE.

We claim that every nonzero minor of $F_r$ of order $k<r$
has absolute value $2^{k-1}$.
Indeed, consider any $k\times k$ submatrix of $F_r$.
Since its entries belong to $\{\pm1\}$, subtracting its first
row from each of the remaining $k-1$ rows yields entries
in $\{0,\pm2\}$ in these rows without changing the determinant.
Factoring out $2$ from each of them shows that the determinant
is divisible by $2^{k-1}$.
For $k\le3$, Hadamard's inequality bounds the determinant's
absolute value by $k^{k/2}<2^k$, which proves the claim
for these values of $k$.

It remains to consider $k\in\{4,5\}$, in which case $r=6$.
Since the rows of $H_6$ form a thick te-interlace~\cite{cv},
every nonzero minor of $H_6$ of order $k$ has absolute value
$2^{k-1}$ by~\cite[Lemma~3.9 and Remark~3.36]{cgv}.
Consider a minor of $F_6$ of order $k$ involving $u_5$.
Substituting~\eqref{eq:exceptional-column} and using
multilinearity gives at most $6-(k-1)$ nonzero terms,
since the $k-1$ columns already present yield zero
determinants.
Each nonzero term has absolute value $2^{k-2}$.
Hence, the minor has absolute value at most $(7-k)2^{k-2}<2^k$.
Since it is divisible by $2^{k-1}$, it must be $0$ or $\pm2^{k-1}$.
This proves the claim and completes the proof of sufficiency.

\smallskip
\noindent
We finally prove the ``moreover'' part. The size $r\times(r+1)$
comes from the first direction, which also gives the $r+1$
maximal minors up to sign: $\det S$, and $\det S_j(a)$ for
$j\in[r]$, with $|\det S_j(a)|=|\det S|/2$.
Transposition preserves the property established above for the
minors of each order $k<r$.
As $B\tr$ has only $r$ columns, each set of $r$ of its rows has
a single maximal minor. Thus, $B\tr$ is TE.
\end{proof}

\begin{proof}[Proof of Theorem~\ref{th:graph}]
\noindent\textit{\ref{it:graph-te}}~$\Rightarrow$~\textit{\ref{it:graph-matrices}}\quad
Suppose that $B$ is TE.
Total equimodularity is closed under taking submatrices and
under equivalence. By Theorem~\ref{th:minimal}~\textit{\ref{it:minimal-exceptions}},
$B$ thus has no submatrix equivalent to $F_4$ or $F_6$.

Suppose that $G(B)$ contains an Eulerian obstruction.
By definition, $B$ contains, up to a column permutation,
a submatrix $[S\colsep a]$ where $S$ is MNTU and $a$ has
an odd number of nonzero entries.
By~\eqref{eq:mntu-parity}, every maximal minor of
$[S\colsep a]$ involving $a$ is odd, whereas $\det S=\pm2$.
Thus, $[S\colsep a]$ is not TE, a contradiction.

\smallskip
\noindent\textit{\ref{it:graph-te}}~$\Leftarrow$~\textit{\ref{it:graph-matrices}}\quad
Suppose that $G(B)$ contains no Eulerian obstruction and
that no submatrix of $B$ is equivalent to $F_4$ or $F_6$.
Assume for a contradiction that $B$ is not TE, and consider
a minimally non-TE submatrix of $B$.
By Theorem~\ref{th:minimal}~\textit{\ref{it:minimal-mntu}}, it is equivalent to
a matrix $[S\colsep a]$ where $S$ is MNTU and $a$ has an odd number of nonzero entries.
Both properties are invariant under permutations and sign
changes of rows and columns.
Hence, the vertices corresponding to the rows and columns of $S$
induce a minimal non-TU Eulerian subgraph of $G(B)$, in which
the vertex of $C$ corresponding to $a$ has an odd number of
neighbors. This is an Eulerian obstruction, a contradiction.

\smallskip
\noindent\textit{\ref{it:graph-matrices}}~$\Rightarrow$~\textit{\ref{it:graph-pivot}}\quad
By the equivalence just proved, $B$ is TE.
Fix an edge $r_ic_j$ of $G(B)$.
After switching as in the definition of the pivot graph, subtract
row~$i$ from the other rows of the selected submatrix.
The block outside row~$i$ and column~$j$ is then $-2D^{ij}$,
so expansion along column~$j$ gives
\begin{equation}\label{eq:minor}
  \bigl|\det B[I\cup\{i\},J\cup\{j\}]\bigr|
  =2^t\bigl|\det D^{ij}[I,J]\bigr|
\end{equation}
for any sets $I$ and $J$ of row and column indices of $D^{ij}$ with $|I|=|J|=t$.
For fixed $I$, the nonzero minors on the left agree in absolute
value since $B$ is TE. By~\eqref{eq:minor}, so do those on the right.
Thus, $D^{ij}$ is TE. Applying~\textit{\ref{it:graph-te}}~$\Rightarrow$~\textit{\ref{it:graph-matrices}}
to $D^{ij}$ shows that the pivot graph at $r_ic_j$ contains no Eulerian obstruction.
Since~\textit{\ref{it:graph-matrices}} already excludes Eulerian obstructions in $G(B)$, this proves~\textit{\ref{it:graph-pivot}}.

\smallskip
\noindent\textit{\ref{it:graph-matrices}}~$\Leftarrow$~\textit{\ref{it:graph-pivot}}\quad
Eulerian obstructions in $G(B)$ are excluded by assumption. We only need
to exclude $F_4$ and $F_6$ up to equivalence.
Suppose that some submatrix of $B$ is equivalent to $F_r$, with $r\in\{4,6\}$.

We claim that the rows of this submatrix have the same support in $B$.
Indeed, any two rows of $F_r$ agree in column~$c_0$ and differ in another column, so the corresponding vertices lie on a negative four-cycle in $G(B)$.
This cycle is a minimal non-TU Eulerian subgraph.
If the two vertices had different neighborhoods, some vertex of $C$ would have exactly one neighbor on the cycle, giving an Eulerian obstruction in $G(B)$.

Consequently, all the other vertices of the copy lie in the pivot graph at the edge corresponding to $r_0c_0$.
As the construction is invariant under switching, they induce $G(\widehat F_r)$, which is the Eulerian obstruction
of Figure~\ref{fig:exceptions}, contradicting~\textit{\ref{it:graph-pivot}}.

In this last implication we used only the absence of Eulerian obstructions in $G(B)$
and of induced copies of $G(\widehat F_4)$ and $G(\widehat F_6)$ in its pivot graphs.
This proves the claim following Theorem~\ref{th:graph}.

\smallskip
\noindent
It remains to prove the ``moreover'' part. If $B$ has no zero entries,
then $G(B)$ is complete bipartite. Let $H$ be an induced Eulerian subgraph having an edge.
In $H$, every vertex of $C\cap V(H)$ has degree $|R\cap V(H)|$, which is therefore even.
A vertex of $C$ outside $H$ has the same number of neighbors in $H$, so $G(B)$ contains no Eulerian obstruction.
\end{proof}

\section{Recognition on supports admitting a TE signing}\label{sec:complexity}

We study the promise problem of deciding whether a matrix $B\in\signs^{m\times n}$ is TE when $|B|$ is known to admit a TE signing.
Given a TE signing $B_0$ of $|B|$, Algorithm~\ref{alg:compare} detects
Eulerian obstructions in $G(B)$ through a search in $G(B\circ B_0)$, where
$\circ$ denotes the entrywise product, for a negative induced cycle with a
pendant vertex in $C$. Section~\ref{sec:tools} solves this search problem
in polynomial time. Section~\ref{sec:comparison}
proves the correctness of Algorithm~\ref{alg:compare}, and
Section~\ref{sec:candidate} constructs $B_0$ when only its existence is known.

\subsection{Negative cycles with independent rows}\label{sec:tools}

\subsubsection{Independent rows in \texorpdfstring{$\Ftwo$}{F2}}\label{sec:binary}

A set $I$ of rows is \textit{independent over $\Ftwo$} if the rows of
$B[I,:]$ are linearly independent over $\Ftwo$.
Given a cycle $Z$ of $G(B)$, we write $I(Z)=\{i:r_i\in V(Z)\}$.

\begin{lemma}\label{lem:independent}
Let $B\in\signs^{m\times n}$, and let $G[I,J]$ be an induced cycle or a
minimal non-TU Eulerian subgraph of $G(B)$ for some $J\subseteq [n]$. Then, $I$ is independent over
$\Ftwo$ if and only if some vertex $c_k$ with $k\notin J$ has an odd
number of neighbors in $G[I,J]$.
\end{lemma}

\begin{proof}
\noindent$(\Rightarrow)$
In both cases $G[I,J]$ is Eulerian, and hence, the rows of $B[I,J]$ sum to zero over $\Ftwo$ because of the parity on the vertex degrees.
If $I$ is independent over $\Ftwo$, the sum of the rows of $B[I,:]$ is
therefore nonzero in some column $k\notin J$. Since $1=-1$ in $\Ftwo$, the same parity argument implies that
$c_k$ has an odd number of neighbors in $G[I,J]$.

\smallskip
\noindent$(\Leftarrow)$
Let $c_k$ be as in the statement, and let $I'\subseteq I$ be the support
of a linear dependence over $\Ftwo$ among the rows of $B[I,:]$.
Since $1=-1$ in $\Ftwo$, every vertex of $C$ has an even number of
neighbors in $R_{I'}$. In particular, $I'\ne I$, as $c_k$ has an odd
number of neighbors in $R_I$.
Suppose that $I'\ne\varnothing$. As $G[I,J]$ is Eulerian, every vertex
$c_j$ with $j\in J$ has an even number of neighbors in $R_I$, hence also
in $R_{I\setminus I'}$. As every row keeps its degree, $G[I',J]$ and
$G[I\setminus I',J]$ are Eulerian, and their edge sets partition that of
$G[I,J]$.
If $G[I,J]$ is an induced cycle, its proper induced subgraph $G[I',J]$ is
a forest, and being Eulerian, it has no edges. This is impossible, as the
rows in $I'$ have degree two in it.
If $G[I,J]$ is a minimal non-TU Eulerian subgraph, each of the two
Eulerian subgraphs has an even number of edges, being the sum of the
degrees in $C$, and hence an even weighted length. As these weighted
lengths add up to $2$ modulo~$4$, one of them is $2$ modulo~$4$,
contradicting minimality.
Hence, $I'=\varnothing$, and $I$ is independent over $\Ftwo$.
\end{proof}

For an independent TE row set, Grappe and Vall\'ee~\cite[Lemma~3.1]{gv}
identify its TU subsets through independence over $\Ftwo$.
The next lemma characterizes, in a matrix of arbitrary rank and without
assuming TE, when all such binary-independent subsets are TU.

\begin{lemma}\label{lem:obstruction}
Let $B\in\signs^{m\times n}$. Then, $G(B)$ contains no Eulerian
obstruction if and only if $B[I,:]$ is TU for every set $I$ of rows
independent over $\Ftwo$.
\end{lemma}

\begin{proof}
\noindent$(\Rightarrow)$
If $B[I,:]$ is not TU for some $I$ independent over $\Ftwo$, it has an MNTU
submatrix $B[I',J]$, and $G[I',J]$ is a minimal non-TU Eulerian
subgraph~\cite{camion,padberg}. As $I'\subseteq I$ is independent,
Lemma~\ref{lem:independent} gives $c_k$, with $k\notin J$, forming with
$G[I',J]$ an Eulerian obstruction.

\smallskip
\noindent$(\Leftarrow)$
If $G[I,J]$ and $c_k$ form an Eulerian obstruction, then $B[I,J]$ is
MNTU~\cite{camion,padberg}, so $B[I,:]$ is not TU, whereas $I$ is
independent over $\Ftwo$ by Lemma~\ref{lem:independent}.
\end{proof}

\subsubsection{Finding a negative induced cycle}\label{sec:search-algorithm}

The condition of Lemma~\ref{lem:obstruction} involves all row sets
independent over $\Ftwo$, which may be exponentially many. Given a TE signing $B_0$ of $|B|$, we use Lemma~\ref{lem:witness}
and Theorem~\ref{th:negative} to reduce this test to a single search
in $G(B\circ B_0)$ for a negative induced cycle with a pendant vertex
in $C$.

Throughout this subsection, $G=G(D)$ for some $D\in\signs^{m\times n}$.
A \emph{witness} is a pair $(Z,c)$ formed by a negative induced cycle $Z$
and a vertex $c\in C\setminus V(Z)$ with exactly one neighbor on $Z$.

\begin{lemma}\label{lem:split}
Let $Z$ be a negative cycle of $G$.
\begin{enumerate}
\renewcommand{\theenumi}{(\roman{enumi})}
\renewcommand{\labelenumi}{\theenumi}
\item\label{it:split-chord}
If $Z$ has a chord $e$, then $e$ and the two paths of $Z$ between its ends
form two cycles shorter than $Z$, exactly one of which is negative.
\item\label{it:split-column}
Let $c\in C\setminus V(Z)$ have $t\ge2$ neighbors on $Z$, which split $Z$
into $t$ paths. If $t\ge3$, or if $t=2$ and both paths have length at
least four, then $c$ and one of these paths form a negative cycle shorter
than $Z$.
\end{enumerate}
\end{lemma}

\begin{proof}
\noindent\textit{\ref{it:split-chord}}\quad
Let $P_1$ and $P_2$ be the two paths of $Z$ between the ends of $e$.
As $Z$ is negative, it has an odd number of negative edges, so exactly one
of $P_1$ and $P_2$ has an odd number of them. Adding $e$ changes both
numbers by the same amount, so exactly one of the cycles formed by $e$
with $P_1$ and with $P_2$ is negative. As the ends of a chord are not
adjacent on $Z$, both paths have length at least two, and both cycles are
shorter than $Z$.

\smallskip
\noindent\textit{\ref{it:split-column}}\quad
Closing each of the $t$ paths through $c$ gives $t$ cycles. Every edge of
$Z$ lies on exactly one of them and every edge joining $c$ to $Z$ on exactly two, so
their total number of negative edges has the same parity as that of $Z$,
which is odd. Hence, one of these cycles is negative.
As the neighbors of $c$ are distinct vertices of $R$, each path has length
at least two. Therefore, if $t\ge3$, or if $t=2$ and both paths have
length at least four, the other paths have total length at least four,
whereas the chosen path is closed by only two edges. Hence, this cycle is
shorter than $Z$.
\end{proof}

\begin{lemma}\label{lem:witness}
The graph $G$ contains a negative cycle whose row set is independent over
$\Ftwo$ if and only if it contains a witness.
\end{lemma}

\begin{proof}
\noindent$(\Rightarrow)$
Let $Z$ be a shortest negative cycle with row set independent over
$\Ftwo$. Every cycle given by Lemma~\ref{lem:split} is shorter than $Z$
and has its rows among those of $Z$, hence independent over $\Ftwo$, so
it cannot be negative. In particular, $Z$ has no chord by
Lemma~\ref{lem:split}~\textit{\ref{it:split-chord}}, and is therefore
induced. By Lemma~\ref{lem:independent}, some $c\in C\setminus V(Z)$ has
an odd number of neighbors on $Z$. By
Lemma~\ref{lem:split}~\textit{\ref{it:split-column}}, this number is not
at least three, so it is one, and $(Z,c)$ is a witness.

\smallskip
\noindent$(\Leftarrow)$
If $(Z,c)$ is a witness, then $Z$ is a negative cycle, and $I(Z)$ is
independent over $\Ftwo$ by Lemma~\ref{lem:independent}.
\end{proof}

Before presenting Algorithm~\ref{alg:search}, we introduce the notation used. 
For a set $L$ of rows and $c\in C$, let $N_L(c)$ be the set of neighbors
of $c$ in $R_L$. A set $J$ of columns is a \emph{set of representatives}
for $L$ if $C_J$ contains exactly one column for each distinct nonempty
$N_L(c)$, and no other column.

\begin{algorithm}[!htbp]
\caption{Finding a negative induced cycle with a pendant vertex in $C$}\label{alg:search}
\begin{pseudocode}
  {$D\in\signs^{m\times n}$.}
  {A witness in $G(D)$, or none.}
\AlgStep Discard the zero rows of $D$, and let $G=G(D)$. \textbf{If} two rows have the same support \textbf{then}
\AlgStep[1.2em] Choose a set $S$ with one row index for each distinct support. Apply this algorithm to $D[S,:]$ and to each $D[S',:]$, where $S'$ is obtained from $S$ by replacing one index with another index of the same support. \textbf{Return} the first witness found, or none.
\AlgStep Find a shortest negative cycle $Q$ in $G$. \textbf{If} none exists, \textbf{return} none.
\AlgStep \textbf{If} some $c\in C\setminus V(Q)$ has exactly one neighbor on $Q$, \textbf{return} $(Q,c)$.
\AlgStep Set $L=I(Q)$. Throughout, $R_L=\{r_i:i\in L\}$, and $N_L(c)$ is the set of neighbors of $c\in C$ in $R_L$.
\AlgStep \textbf{Repeat}
\AlgStep[1.2em] In $G-R_L$, find a shortest path $P$ whose ends $u,v\in C$ satisfy $N_L(u)\ne N_L(v)$, both nonempty. \textbf{If} no such path exists, \textbf{break}.
\AlgStep[1.2em] Choose $C_J$ with one vertex for each distinct nonempty $N_L(c)$. Include $u,v$. For each other neighborhood, choose a vertex adjacent to a row of $P$ whenever possible.
\AlgStep[1.2em] Find a $u$--$v$ path $T$ in $G[L,J]$ such that $Z=P\cup T$ is a negative cycle.
\AlgStep[1.2em] \textbf{While} $Z$ has a chord $e$, replace $Z$ by the unique negative cycle formed by $e$ and one of the two paths of $Z$ between its ends.
\AlgStep[1.2em] \textbf{If} some $c\in C\setminus V(Z)$ has exactly one neighbor on $Z$, \textbf{return} $(Z,c)$.
\AlgStep[1.2em] Add the indices of the rows on $P$ to $L$.
\AlgStep \textbf{For each} connected component $H$ of $G-R_L$ that contains a vertex of $R$ \textbf{do}
\AlgStep[1.2em] Set $I=\{h:r_h\in V(H)\}$. If possible, add to $I$ one $i\in L$ such that $r_i$ has a neighbor in $H$.
\AlgStep[1.2em] \textbf{If} $|I|\ge2$, apply this algorithm to $D[I,:]$.
\AlgStep \textbf{Return} the first witness found at step~15, or none.
\end{pseudocode}
\end{algorithm}

\begin{figure}[H]
\centering
\begin{tikzpicture}[manuscript graph,
    witness/.style={line width=2pt}, scale=0.8]
  \node[row mark] (r1) at (-0.9,1.35) {$r_1$};
  \node[row mark] (r2) at (1.55,1.35) {$r_2$};
  \node[row mark] (r3) at (0.35,0) {$r_3$};
  \node[row mark] (r4) at (-0.9,-1.35) {$r_4$};
  \node[row mark] (r5) at (1.55,-1.35) {$r_5$};
  \node[vertex] (r6) at (-3.35,0.95) {$r_6$};
  \node[vertex] (r7) at (-3.35,-0.95) {$r_7$};
  \node[column mark] (c1) at (-2.15,0.55) {$c_1$};
  \node[column mark] (c2) at (-2.15,-0.55) {$c_2$};
  \node[column mark,draw=graphneg,text=graphneg,line width=1.1pt] (c3) at (0.35,1.95) {$c_3$};
  \node[column mark] (c4) at (2.7,0) {$c_4$};
  \node[column mark] (c5) at (0.35,-1.95) {$c_5$};
  \node[column mark] (c6) at (-4.35,0) {$c_6$};
  \draw (r1)--(c3)--(r2);
  \draw[negative edge] (r2)--(c4);
  \draw (c1)--(r3)--(c4);
  \draw (c1)--(r4)--(c5)--(r5)--(c4);
  \draw (c2)--(r3);
  \draw (c2)--(r4);
  \draw[witness] (r1)--(c1)--(r6)--(c6);
  \draw[witness,negative edge] (c6)--(r7);
  \draw[witness] (r7)--(c2)--(r1);
\end{tikzpicture}
\caption{A graph $G$ at step~13 of Algorithm~\ref{alg:search}, with
$L=\{1,\ldots,5\}$; shaded circles are the rows of $R_L$ and dashed edges are negative. As
$N_L(c_1)=N_L(c_2)=\{r_1,r_3,r_4\}$, a set of representatives contains
only one of $c_1$ and $c_2$, and the path $c_1r_6c_6r_7c_2$ of $G-R_L$
cannot serve as $P$ at step~7.  If step~14 retains $r_1$, the bold six-cycle
of the resulting call is negative, and $c_3$ is a pendant vertex, as its
other neighbor $r_2$ is not retained.}
\label{fig:groups}
\end{figure}
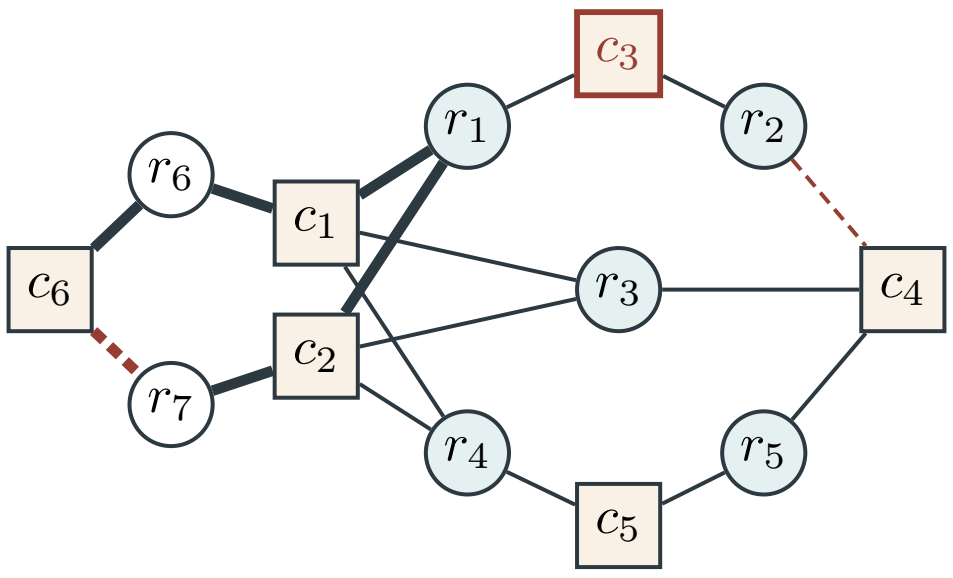

\paragraph{Explaining Algorithm~\ref{alg:search}.} Algorithm~\ref{alg:search} applies to
$D=B\circ B_0$ in Section~\ref{sec:comparison}, and to other signings in
Section~\ref{sec:candidate}. 
Steps~1--2 reduce to distinct row supports. By
Lemma~\ref{lem:independent}, a witness uses at most one row per support (e.g., either $(1,0,1)$ or $(1,0,-1)$),
but its sign may depend on which row of that support is used. Step~2
therefore tries one row per support, and each set that differs from it in
a single row.
Step~3 takes a shortest negative cycle $Q$. If $Q$ has no pendant vertex
in $C$, the algorithm grows a set $L$ of rows, starting from $I(Q)$, so
that $G[L,J]$ keeps a negative cycle for a set $J$ of representatives.
Each iteration attaches to $G[L,J]$ a shortest path $P$ of $G-R_L$
between two columns with distinct neighborhoods in $R_L$ (step~7), closes
it into a negative cycle (step~9) and removes its chords (step~10).
Either a witness appears (step~11), or the rows of $P$ join $L$ (step~12).
When no such path is left, the algorithm applies itself to each connected
component of $G-R_L$ together with one row of $L$ (steps~13--15), as
Figure~\ref{fig:groups} illustrates.

In Lemmas~\ref{lem:supports}--\ref{lem:recursive}, steps refer to Algorithm~\ref{alg:search}.

\begin{lemma}[Steps~1--2]\label{lem:supports}
If two rows of $D$ have the same nonempty support, then $G$ has a witness
if and only if one of the instances of step~2 has one.
\end{lemma}

\begin{proof}
All columns are kept, so a witness of an instance is a witness of $G$.
Conversely, let $(Z,c)$ be a witness of $G$. By
Lemma~\ref{lem:independent}, the rows of $Z$ are independent over $\Ftwo$
and hence have distinct supports. Replacing each of them by the chosen row
with the same support preserves inducedness and the neighbors of $c$.
If the new cycle is positive, the product of the two signs at some
replaced row has changed, and undoing this substitution alone gives a
negative cycle.
\end{proof}

For a set $L$ of rows, the \emph{class} of a column $c$ with
$N_L(c)\ne\varnothing$ is the set of columns with the same neighborhood in
$R_L$, so that a set of representatives contains exactly one column of each
class. A path of $G-R_L$ is \emph{admissible} if its ends are columns with
distinct nonempty neighborhoods in $R_L$.
We call $L$ \emph{good} if, for some set $J$ of representatives,
$G[L,J]$ is $2$-connected, contains a negative cycle and has degree two at
every vertex of $R_L$. If $G$ has no negative four-cycle, this holds for
every $J$. Indeed, let $c,d$ be columns in the same class, and $r$ a common
neighbor in $R_L$. For any other common neighbor $r'$ in $R_L$, the
four-cycle $rcr'dr$ is positive, so $w_{r'c}w_{r'd}=w_{rc}w_{rd}$.
Thus, $c$ and $d$ agree on $R_L$ up to sign, and changing representatives
amounts to relabeling and switching at some vertex.

\begin{lemma}[Steps~3--5]\label{lem:initial}
If the row supports are distinct and step~5 is reached, then $G$ has no
negative four-cycle, $|L|\ge3$, and $L$ is good.
\end{lemma}

\begin{proof}
\noindent\textit{Step~3.}\quad
Let $G^\pm$ be the graph with two vertices $x^+$ and $x^-$ for each vertex
$x$ of $G$, in which each positive edge $xy$ of $G$ yields the edges
$x^+y^+$ and $x^-y^-$, and each negative one yields $x^+y^-$ and $x^-y^+$.
Erasing the superscripts maps each walk of $G^\pm$ from $v^+$ to $v^-$
to a closed walk of $G$ through $v$ of the same length. This closed walk
is negative, as the superscript changes exactly along negative edges.
Conversely, every negative closed walk of $G$ through $v$ arises in this
way, starting from $v^+$. Hence, computing a shortest path from $v^+$ to
$v^-$ for each vertex $v$ gives a shortest negative closed walk $Q$ of $G$
in polynomial time. It is an induced cycle: a repeated
vertex would split it into two shorter closed walks, one of which is
negative, and a chord would give a shorter negative cycle by
Lemma~\ref{lem:split}~\textit{\ref{it:split-chord}}.

\smallskip
\noindent\textit{Step~4.}\quad
As the row supports are distinct, the two rows of every four-cycle differ
in some column, which lies outside the cycle and has exactly one neighbor
on it. If $G$ had a negative four-cycle, $Q$ would be one, and step~4
would return it. Hence, $Q$ has length at least six, and $|L|\ge3$.

\smallskip
\noindent\textit{Step~5.}\quad
As $Q$ is induced, each column of $Q$ has exactly two neighbors on $Q$,
namely the two rows next to it along $Q$. By step~4, no other column has
exactly one neighbor on $Q$. By
Lemma~\ref{lem:split}~\textit{\ref{it:split-column}} and the minimality of
$Q$, none has at least three, or two that split $Q$ into paths of length
at least four. Hence, every nonempty set $N_L(c)$ consists of the two rows
next to some column of $Q$. As $Q$ has length at least six, distinct
columns of $Q$ give distinct sets, so the columns of $Q$ form a set $J$ of
representatives, and $G[L,J]=Q$.
\end{proof}

\begin{lemma}[Steps~7--12]\label{lem:augmentation}
Suppose that $G$ has no negative four-cycle, $L$ is good and step~7 finds
a path $P$. Then, step~9 is feasible, and if step~12 is reached, the
enlarged set $L$ is good.
\end{lemma}

\begin{proof}
Step~7 finds a shortest admissible path $P$, and step~8 chooses one column
in each class. Write $P=u\,p_1\,d_1\,p_2\cdots d_{s-1}\,p_s\,v$, with rows
$p_1,\ldots,p_s$ and internal columns $d_1,\ldots,d_{s-1}$.

\smallskip
\noindent\textit{Step~7.}\quad
A chord of $P$ would give a shorter path with the same ends, hence a
shorter admissible path, so $P$ is induced. If an internal column of $P$
had a neighbor in $R_L$, its neighborhood would differ from that of $u$ or
of $v$, and the subpath of $P$ between this column and that end would be a
shorter admissible path. Hence, the internal columns of $P$ have no
neighbor in $R_L$, and $P$ and $G[L,J]$ have only $u$ and $v$ in common.

\smallskip
\noindent\textit{Step~8.}\quad
As $N_L(u)$ and $N_L(v)$ are distinct and nonempty, $u$ and $v$ can
represent their classes, so step~8 is feasible. Its rule for the other
classes is used for step~12.

\smallskip
\noindent\textit{Step~9.}\quad
As $G[L,J]$ is $2$-connected, Menger's theorem gives two disjoint paths
from $u$ and $v$ to distinct vertices of a negative cycle $W$ of $G[L,J]$,
sharing only their ends with $W$; a path may have length zero. Together
with either of the two paths of $W$ between these ends, they form a
$u$--$v$ path of $G[L,J]$. As $W$ is negative, the two $u$--$v$ paths
obtained in this way have opposite sign products, and one of them serves
as $T$.

\smallskip
\noindent\textit{Steps~10--11.}\quad
Each row of $T$ has degree two in $G[L,J]$, so its two edges in $G[L,J]$
both lie on $T$. Hence, every chord of $Z=P\cup T$, and every edge from a
row of $P$ to $C_J\setminus\{u,v\}$, joins some $p_i$ to some
$x\in C_J\setminus\{u,v\}$. Suppose that such an edge exists.

\noindent\textit{Case~1: $s\ge2$.} The subpath of $P$ from its nearer end
to $p_i$, followed by $x$, has length $2\min\{i,s-i+1\}<2s$. It is
admissible, as $N_L(x)$ differs from $N_L(u)$ and $N_L(v)$, which
contradicts the choice of $P$.

\noindent\textit{Case~2: $s=1$ and $Z$ is induced.} Then, $x\notin V(T)$,
as otherwise $p_1x$ would be a chord of $Z$. As $x\in C_J$ has no neighbor
among the rows of $T$, its only neighbor on $Z$ is $p_1$, so step~11
returns a witness.

\noindent\textit{Case~3: $s=1$ and $Z$ has a chord.} By
Lemma~\ref{lem:split}~\textit{\ref{it:split-chord}}, each replacement at
step~10 is well defined. Every chord of $Z$, and of each cycle replacing
it, is incident with $p_1$, so $p_1$ stays on $Z$. The first chord joins
$p_1$ to an internal column of $T$, so the first replacement drops an end
of $P$, say $u$, together with the neighbor of $u$ on $T$. As $u$ has no
other neighbor on $Z$, its only neighbor on the final cycle is $p_1$, and
step~11 returns a witness.

\smallskip
\noindent\textit{Step~12.}\quad
By the above, the rows of $P$ have no neighbor in $C_J$ other than $u$
and $v$. By the rule of step~8, every column with a nonempty neighborhood
in $R_L$ and a neighbor on $P$ is in the class of $u$ or of $v$.
Let $c\ne u$ be in the class of $u$. Then, $c\notin V(Z)$, and its only
neighbor on $T$ is the neighbor of $u$ on $T$. As step~11 returned no
witness, $c$ has a neighbor $p_i$ on $P$. If $i>1$, the path
$c\,p_i\,d_i\cdots p_s\,v$ would be admissible and shorter than $P$.
Hence, every column in the class of $u$ has $p_1$ as its only neighbor on
$P$, and similarly every column in the class of $v$ has $p_s$ as its only
neighbor on $P$. Thus, the classes remain classes after adding the rows of
$P$ to $L$.

Now let $c$ be a column with no neighbor in $R_L$ and a neighbor on $P$,
other than $d_1,\ldots,d_{s-1}$. Then, $c\notin V(Z)$, and its neighbors on
$Z$ lie on $P$. As step~11 returned no witness, $c$ has at least two
neighbors on $P$. If two such neighbors $p_i,p_j$ satisfied $j\ge i+2$,
replacing the subpath between them by $p_i c p_j$ would give a shorter
admissible path.
Hence, $c$ has exactly the neighbors $p_i$ and $p_{i+1}$ for some $i$,
like $d_i$.

Therefore, adding $d_1,\ldots,d_{s-1}$ to $C_J$ gives a set of
representatives for the enlarged $L$, and the effect on $G[L,J]$ is to add
the path $P$, whose ends $u\ne v$ lie in $G[L,J]$ and whose other vertices
are new. As the $d_i$ have no neighbor in $R_L$, the rows of $L$ keep
degree two, and each row of $P$ has degree two. Adding such a path
preserves $2$-connectivity and the negative cycle $W$, so the enlarged $L$
is good.
\end{proof}

\begin{lemma}[Steps~13--15]\label{lem:recursive}
Suppose that $G$ has no negative four-cycle, $L$ is good and step~7 finds
no path. Then, $G$ has a witness if and only if one of the instances of
step~15 has one, for any choices in step~14.
\end{lemma}

\begin{proof}
\noindent$(\Leftarrow)$
Each instance of step~15 consists of some rows and all columns of $D$, so
its graph is the subgraph of $G$ induced by these rows and $C$. Hence, a
witness of an instance is a witness of $G$.

\smallskip
\noindent$(\Rightarrow)$
First, note that, for each connected component $H$ of $G-R_L$, the columns
of $H$ with a nonempty neighborhood in $R_L$ all have the same
neighborhood, say $N_H$, in $R_L$: otherwise, as step~7 finds no path, a
path of $H$ between two of them with distinct neighborhoods would qualify
at step~7. Hence, every row of $R_L$ with a neighbor in $H$ lies in $N_H$,
and its neighbors in $H$ are exactly these columns.
Let $(Z,c)$ be a witness of $G$, and let $J$ be a set of representatives
for $L$.

\noindent\textit{Case~1: $I(Z)\cap L=\varnothing$.}
The cycle $Z$ lies in a connected component $H$ of $G-R_L$. The instance
of step~15 for $H$ contains the rows of $Z$ and all columns, so $(Z,c)$ is
a witness of it.

\noindent\textit{Case~2: $I(Z)\subseteq L$.}
Let $r$ be the neighbor of $c$ on $Z$, and let $x,y$ be the two neighbors
of $r$ on $Z$. As $Z$ is induced, $N_L(x)$ and $N_L(y)$ contain exactly two
rows of $Z$ each, namely the neighbors of $x$ and of $y$ on $Z$. If they
were equal, $Z$ would be a four-cycle, which is positive by
Lemma~\ref{lem:initial}. Hence, $N_L(x)\ne N_L(y)$. These two sets and
$N_L(c)$ contain $r$, and the classes of columns whose neighborhood
contains $r$ are represented by neighbors of $r$ in $G[L,J]$. As $r$ has
degree two in $G[L,J]$, $N_L(c)$ equals $N_L(x)$ or $N_L(y)$. Thus, $c$
has a second neighbor on $Z$, a contradiction.

\noindent\textit{Case~3: $I(Z)\cap L\ne\varnothing$ and $I(Z)\setminus L\ne\varnothing$.}
Let $a\,q_1\cdots q_t\,b$ be a maximal subpath of $Z$ whose rows lie
outside $L$, and let $\ell$ and $\ell'$ be the rows of $Z$ before $a$ and
after $b$, which lie in $L$. The subpath lies in a connected component $H$
of $G-R_L$, and $N_L(a)$ and $N_L(b)$ are nonempty, so both equal $N_H$.
In particular, $a$ is adjacent to $\ell'$. As $Z$ is induced, $\ell'=\ell$,
so $\ell$ is the only row of $Z$ in $L$, and all other vertices of $Z$ lie
in $H$.
As $\ell$ has a neighbor in $H$, step~14 retains some row $r_i$ of $L$
with a neighbor in $H$. If $r_i=\ell$, let $Z'=Z$. Otherwise, $r_i$ and
$\ell$ have the same neighbors in $H$, and the four-cycle $\ell ar_ib\ell$
is positive. Hence, replacing $\ell$ by $r_i$ gives a negative induced
cycle $Z'$.
The two neighbors of $r_i$ in $C_J$ represent distinct classes, so one of
them, $z$, satisfies $N_L(z)\ne N_H$. Thus, $z$ is not in $H$ and has no
neighbor among the rows of $H$, so its only neighbor on $Z'$ is $r_i$.
Hence, $(Z',z)$ is a witness of the instance of step~15 for $H$
(Figure~\ref{fig:groups}).
\end{proof}

\begin{theorem}\label{th:negative}
Given $D\in\signs^{m\times n}$, Algorithm~\ref{alg:search} finds a witness
in $G(D)$ or decides that none exists, in polynomial time.
\end{theorem}

\begin{proof}
Every returned pair is a witness: its cycle is negative and induced by
steps~3 and~10, its vertex is checked at step~4 or~11, and calls keep all
columns. We show by induction on the number of rows that a
witness is found whenever one exists. Step~2 is justified by
Lemma~\ref{lem:supports}. If step~3 finds no negative cycle, there is no
witness. If step~5 is reached, Lemmas~\ref{lem:initial}
and~\ref{lem:augmentation} show that $L$ is good at each execution of
step~7, and Lemma~\ref{lem:recursive} reduces the search to instances with
fewer rows, as $|L|\ge3$.

Each iteration of steps~6--12 but the last adds a row to $L$, so a call
performs at most $m+1$ of them, each using breadth-first searches, a flow
computation with unit vertex capacities and at most $m+n$ chord
replacements. Step~2 occurs only at the root, with at most $m+1$
instances, since calls keep all columns and hence distinct supports.
A call on $b\ge2$ rows with distinct supports generates at most $b-1$
calls, including itself: its recursive calls have $b_j\ge2$ rows with
$\sum_j(b_j-1)\le b-|L|\le b-3$, as the components are disjoint and each
call retains at most one row of $L$. Hence, the running time is polynomial.
\end{proof}

\subsection{Recognition given a TE signing}\label{sec:comparison}

Here, we complete the proof of the correctness of the following algorithm.

\begin{algorithm}[!htbp]
\caption{TE recognition given a TE signing}\label{alg:compare}
\begin{pseudocode}
  {$B\in\signs^{m\times n}$ and a TE signing $B_0$ of $|B|$.}
  {Whether $B$ is TE.}
\AlgStep Form the entrywise product $D=B\circ B_0$.
\AlgStep \textbf{If} Algorithm~\ref{alg:search} finds a negative induced
cycle of $G(D)$ with a pendant vertex in $C$, \textbf{return no}.
\AlgStep Partition $[m]$ into groups so that two indices
belong to the same group if and only if the corresponding
rows of $|B|$ are identical.
\AlgStep \textbf{For each} group $X$ \textbf{do}
\AlgStep[1.2em] \textbf{If} $B[X,:]$ contains a submatrix
equivalent to $F_4$ or $F_6$, \textbf{return no}.
\AlgStep \textbf{Return yes}.
\end{pseudocode}
\end{algorithm}

\begin{theorem}\label{th:reference}
Let $B,B_0\in\signs^{m\times n}$ have the same support
and suppose that $B_0$ is TE.
Then, $B$ is TE if and only if both of the following
conditions hold.
\begin{enumerate}
\renewcommand{\theenumi}{\roman{enumi}}
\renewcommand{\labelenumi}{(\theenumi)}
\item\label{it:reference-exceptions}
$B$ contains no submatrix equivalent to $F_4$ or $F_6$.
\item\label{it:reference-cycle}
For every induced cycle $Z$ of $G(B)$ whose weighted length
is congruent to $2$ modulo $4$, no vertex in $C\setminus V(Z)$
has exactly one neighbor
on $Z$.
\end{enumerate}
Moreover, given $B$ and $B_0$, one can decide in polynomial
time whether $B$ is TE.
\end{theorem}

\begin{proof}[Proof of Theorem~\ref{th:reference}]
\noindent$(\Rightarrow)$
Suppose that $B$ is TE. By Theorem~\ref{th:graph},
\textit{(\ref{it:reference-exceptions})} holds and $G(B)$ contains no
Eulerian obstruction.
Every proper induced Eulerian subgraph of a cycle is edgeless.
Hence, an induced cycle of weighted length congruent to $2$ modulo $4$
is a minimal non-TU Eulerian subgraph, and a violation
of~\textit{(\ref{it:reference-cycle})} would yield an Eulerian obstruction.

\smallskip
\noindent$(\Leftarrow)$
Assume~\textit{(\ref{it:reference-exceptions})}
and~\textit{(\ref{it:reference-cycle})}.
Let $D=B\circ B_0$. Over $\Ftwo$, the matrices $B$, $B_0$ and $D$
coincide, so their row sets independent over $\Ftwo$ are the same.
By Theorem~\ref{th:graph} and Lemma~\ref{lem:obstruction}, $B_0[I,:]$ is TU
for each such set $I$.

Let $Z$ be an induced cycle of length $2k$, and let
$c\in C\setminus V(Z)$ have exactly one neighbor on $Z$.
By Lemma~\ref{lem:independent}, $I(Z)$ is independent over $\Ftwo$, so $B_0[I(Z),:]$ is TU,
and the sign product of $Z$ in $G(B_0)$ is $(-1)^k$.
In $G(D)$, the cycle $Z$ is then negative if and only if its weighted length
in $G(B)$ is congruent to $2$ modulo $4$.
Thus,~\textit{(\ref{it:reference-cycle})} holds if and only if $G(D)$
contains no witness.

Now, let $I$ be a set of rows independent over $\Ftwo$.
By Lemma~\ref{lem:witness}, every cycle of $G(D[I,:])$ is positive.
After switching, we may assume that all edges of a spanning forest are positive.
Any other edge forms a positive cycle with the path of the forest
between its endpoints, and is therefore positive as well.
Thus, $B[I,:]$ agrees with $B_0[I,:]$ up to switching, and $B[I,:]$ is TU.
Lemma~\ref{lem:obstruction} then excludes Eulerian obstructions in $G(B)$,
and $B$ is TE by~\textit{(\ref{it:reference-exceptions})} and Theorem~\ref{th:graph}.

\smallskip
\noindent
By the above and Theorem~\ref{th:negative}, steps~1--2 of Algorithm~\ref{alg:compare} test~\textit{(\ref{it:reference-cycle})}.
If no witness is found, the argument just given excludes all Eulerian obstructions in $G(B)$ independently of~\textit{(\ref{it:reference-exceptions})}.
The proof of Theorem~\ref{th:graph} then puts the rows of every copy of $F_4$ or $F_6$ in a single group of rows with equal supports.
It therefore suffices to test~\textit{(\ref{it:reference-exceptions})} inside these groups, as steps~3--5 do.

At step~5, for each $r\in\{4,6\}$, we enumerate all $r$-subsets of $X$ and try the $2^r r!$ signed orderings of these rows.
In each ordering, we scan the columns in their common support and count the column vectors up to sign, with the first entry normalized to $+1$.
A copy exists in that ordering exactly when every column type of $F_r$ occurs with at least its required multiplicity.
As $r\le6$, this test takes polynomial time, and so does the search of Theorem~\ref{th:negative}.
\end{proof}

In particular, every matrix $B$ with entries in $\{\pm1\}$ is recognized in
polynomial time with no further assumption: its support is the all-ones
matrix, which is TE as it has rank one, so Algorithm~\ref{alg:compare}
applies with $B_0=|B|$.

\subsection{Finding a TE signing of the support}\label{sec:candidate}

Here, only the support of the matrix to be tested is given, and we
construct a signing of it that is TE whenever one exists. We denote this
support by $A\in\{0,1\}^{m\times n}$.
Let $Z$ be an induced cycle of $G(A)$ with $I(Z)$ independent over $\Ftwo$.
In every TE signing of $A$, the rows indexed by $I(Z)$ form a TU matrix,
by Theorem~\ref{th:graph} and Lemma~\ref{lem:obstruction}.
Thus, $Z$ has weighted length divisible by four in each such signing.

For each edge $e$ of $G(A)$, introduce a variable $y_e\in\Ftwo$
and assign $e$ the sign $(-1)^{y_e}$. The condition on $Z$ becomes
\begin{equation}\label{eq:cycle-sign}
  \sum_{e\in E(Z)}y_e\equiv\tfrac12|E(Z)|\pmod 2.
\end{equation}

Removing zero and duplicate rows from $A$, Algorithm~\ref{alg:candidate}
first obtains $A'$. Let $E$ be the edge set of $G(A')$. For a cycle $Z$ of
$G(A')$, its \emph{incidence vector} $\chi^Z\in\Ftwo^E$ has entry $1$ at
$e$ if $e\in E(Z)$, and $0$ otherwise. For a subspace $U$ of $\Ftwo^E$, we
write $U^\perp=\{x\in\Ftwo^E: x\tr u=0\text{ for all }u\in U\}$.
Induced cycles with independent rows may still be exponentially many in
$G(A')$. Instead of imposing~\eqref{eq:cycle-sign} on all of them, the
algorithm finds, by means of Theorem~\ref{th:negative}, a basis of the
span of their incidence vectors, and imposes~\eqref{eq:cycle-sign} only on
the corresponding cycles.
We denote by $B_0$ the resulting signing of $A$.

\begin{algorithm}[!htbp]
\caption{Constructing a TE signing when one exists}\label{alg:candidate}
\begin{pseudocode}
  {A matrix $A\in\{0,1\}^{m\times n}$.}
  {A signing $B_0$ of $A$ that is TE whenever $A$ admits a TE signing.}
\AlgStep Let $I$ consist of one row index for each distinct nonempty row support of $A$. Set $A'=A[I,:]$.
\AlgStep Set $\mathfrak{L}=\varnothing$.
\AlgStep \textbf{Repeat}
\AlgStep[1.2em] Let $U$ be the span in $\Ftwo^E$ of the vectors $\chi^Z$, $Z\in\mathfrak{L}$.
\AlgStep[1.2em] \textbf{For each} $x$ in a basis of $U^\perp$ \textbf{do}
\AlgStep[2.4em] Run Algorithm~\ref{alg:search} on the signing of $A'$ with edge signs $(-1)^{x_e}$.
\AlgStep[2.4em] \textbf{If} it returns a witness $(Z,c)$, add $Z$ to $\mathfrak{L}$ and \textbf{break}.
\AlgStep \textbf{Until} no cycle is added.
\AlgStep Solve over $\Ftwo$ the system consisting of one equation~\eqref{eq:cycle-sign} for each $Z\in\mathfrak{L}$ and sign each edge $e$ by $(-1)^{y_e}$.
\AlgStep Restore the zero rows and copy each signed row to its duplicates. \textbf{Return} the resulting signing $B_0$.
\end{pseudocode}
\end{algorithm}

In Lemmas~\ref{lem:basis} and~\ref{lem:promise}, steps refer to
Algorithm~\ref{alg:candidate}.

\begin{lemma}[Steps~1--8]\label{lem:basis}
The loop of steps~3--8 ends after at most $|E|$ additions to
$\mathfrak L$. At its end, the vectors $\chi^Z$, $Z\in\mathfrak L$, are
linearly independent, and their span $U$ contains $\chi^Z$ for every
induced cycle $Z$ of $G(A')$ with $I(Z)$ independent over $\Ftwo$.
\end{lemma}

\begin{proof}
\noindent\textit{Steps~1--5.}\quad
Step~1 keeps one row per distinct nonempty support, so the rows of $A'$
are nonzero and pairwise distinct, and step~2 starts with an empty list.
At each iteration, steps~4--5 compute $U$ and a basis of $U^\perp$ by
Gaussian elimination over $\Ftwo$. Each vector $x$ of this basis defines
the signing of $A'$ with edge signs $(-1)^{x_e}$, in which a cycle $Z$ is
negative exactly when $x\tr\chi^Z=1$.

\smallskip
\noindent\textit{Steps~6--7.}\quad
Let $Z$ be added at step~7 for some $x\in U^\perp$. As $Z$ is negative in
the signing defined by $x$, we have $x\tr\chi^Z=1$, so $\chi^Z\notin U$.
Hence, each addition increases $\dim U$, and at most $|E|$ additions
occur. Moreover, $Z$ has a pendant vertex in $C$, so $I(Z)$ is
independent over $\Ftwo$ by Lemma~\ref{lem:independent}.

\smallskip
\noindent\textit{Step~8.}\quad
Suppose that the loop ends, and let $Z$ be an induced cycle of $G(A')$
with $I(Z)$ independent over $\Ftwo$. If $\chi^Z\notin U$, then some $x$
in the basis of $U^\perp$ used at the last iteration satisfies
$x\tr\chi^Z=1$, so $Z$ is negative in the signing defined by $x$. By
Lemma~\ref{lem:witness}, this signing has a witness, and by
Theorem~\ref{th:negative}, step~6 finds one, so step~7 adds a cycle, a
contradiction. Hence, $\chi^Z\in U$.
\end{proof}

\begin{lemma}[Steps~9--10]\label{lem:promise}
The system of step~9 has a solution. If $A$ admits a TE signing, the
signing $B_0$ returned at step~10 is TE.
\end{lemma}

\begin{proof}
\noindent\textit{Step~9.}\quad
By Lemma~\ref{lem:basis}, the left-hand sides of the equations are
linearly independent, so the system has a solution $y$. Its consistency
alone does not ensure that the right-hand sides of~\eqref{eq:cycle-sign}
respect every linear dependence among cycles. This is where the promise is
used.

\smallskip
\noindent\textit{Step~10.}\quad
Suppose that $A$ admits a TE signing $\bar B$, and let $I$ be the set of
rows retained at step~1. Let $\bar y$ encode the signs of $\bar B[I,:]$.
By the beginning of this subsection, $\bar y$ satisfies~\eqref{eq:cycle-sign}
for every induced cycle with independent rows, and in particular for every
$Z\in\mathfrak L$. So does $y$, hence $y+\bar y\in U^\perp$. By
Lemma~\ref{lem:basis}, the signings $B_0[I,:]$ and $\bar B[I,:]$ thus have
the same sign product on every induced cycle with independent rows.
As $\bar B[I,:]$ is TE, by Theorem~\ref{th:reference} it suffices to check
that $B_0[I,:]$ satisfies~\textit{(\ref{it:reference-exceptions})}
and~\textit{(\ref{it:reference-cycle})}.

We first check~\textit{(\ref{it:reference-exceptions})}. Any two rows of
$A'$ are distinct and nonzero, hence independent over $\Ftwo$, so every
four-cycle is positive in both signings. In contrast, the cycle
$r_0c_0r_1c_1r_0$ is negative in $G(F_4)$ and in $G(F_6)$. As switching
preserves cycle signs, no submatrix of $B_0[I,:]$ is equivalent to $F_4$
or $F_6$.

We now check~\textit{(\ref{it:reference-cycle})}. Let $Z$ be an induced
cycle, and suppose that some $c\in C\setminus V(Z)$ has exactly one
neighbor on $Z$. Then, $I(Z)$ is independent over $\Ftwo$ by
Lemma~\ref{lem:independent}, and $Z$ has the same sign product in both
signings. Thus, its weighted length in $G(B_0[I,:])$ is divisible by four,
as in $G(\bar B[I,:])$.

Hence, $B_0[I,:]$ is TE. Since restoring the zero rows and duplicating the
retained rows preserves TE, $B_0$ is TE as well.
\end{proof}

\begin{theorem}\label{th:candidate}
The signing $B_0$ returned by Algorithm~\ref{alg:candidate} can be
constructed in polynomial time and is TE whenever $A$ admits a TE signing.
Consequently, deciding whether a matrix is TE and deciding whether
a $0,1$ matrix admits a TE signing are equivalent under polynomial-time Turing reductions.
\end{theorem}

\begin{proof}
By Lemma~\ref{lem:promise}, $B_0$ is TE whenever $A$ admits a TE signing.
Each iteration of steps~3--8 runs Algorithm~\ref{alg:search} at most
$|E|$ times, each in polynomial time by Theorem~\ref{th:negative}, and
performs linear algebra over $\Ftwo$ in dimension $|E|$. By
Lemma~\ref{lem:basis}, at most $|E|+1$ iterations occur, and steps~1, 9
and~10 take polynomial time. Hence, $B_0$ is constructed in polynomial
time.

Since $A$ admits a TE signing if and only if $B_0$ is TE, deciding whether
$A$ admits a TE signing reduces to constructing $B_0$ and testing whether
it is TE.
Conversely, given $B$, we first ask an oracle whether $A=|B|$ admits a TE
signing. If it does not, then $B$ is not TE. Otherwise, we construct
$B_0$ and run Algorithm~\ref{alg:compare} on $B$ and $B_0$.
\end{proof}

We conclude with some remarks on the promise.
A \emph{three-path configuration} is an induced subgraph formed by three
internally vertex-disjoint paths between nonadjacent vertices $r\in R$ and
$c\in C$, that is, an induced theta~\cite{theta} whose ends lie in $R$ and
in $C$, respectively.
If $A$ admits a TE signing, then $G(A)$ contains none: whatever the signing,
two of the paths form a cycle of weighted length $2$ modulo
$4$~\cite{truemper}, which forms an Eulerian obstruction with the neighbor
of $r$ on the third path, contradicting Theorem~\ref{th:graph}.
The converse fails. The graph of Figure~\ref{fig:chorded} has no three-path
configuration, yet the displayed matrix is not TE and satisfies both
conditions of Theorem~\ref{th:reference}, so its support admits no TE
signing. Algorithm~\ref{alg:candidate} still outputs a signing on this
support, so its output alone does not certify the promise.

By Theorem~\ref{th:candidate}, recognizing supports that admit a TE signing
is equivalent to unrestricted TE recognition.
Both are also equivalent to detecting an Eulerian obstruction in $G(B)$.
One direction follows from Theorem~\ref{th:graph}, by checking the two
exceptions separately.
Conversely, apply a TE oracle to the submatrix $B'$ obtained by keeping
one row of $B$ per distinct nonempty support.
If $B'$ is not TE, then $G(B')$ contains an Eulerian obstruction, for
otherwise Theorem~\ref{th:graph} and its proof would give a copy of $F_4$
or $F_6$ whose rows have the same support in $B'$, which is impossible.
If $B'$ is TE, restoring zero rows and duplicating the retained rows gives
a TE signing of $|B|$, so steps~1--2 of Algorithm~\ref{alg:compare} decide
whether $G(B)$ contains an Eulerian obstruction.

\section{Symmetric matrices}\label{sec:symmetric}

A symmetric matrix in $\signs^{n\times n}$ can be interpreted as the adjacency
matrix $A(G)$ of a unique signed graph $G$ on $[n]$, possibly with loops.
As $A(G)$ is the direct sum of the adjacency matrices of the
connected components of $G$, we may assume $G$ to be connected.

\emph{Duplicating a vertex $u$ up to sign} means adding a new vertex $u'$
and choosing $\varepsilon\in\{\pm1\}$ as follows. Every neighbor $x\ne u$
of $u$ becomes a neighbor of $u'$, with $w_{u'x}=\varepsilon w_{ux}$.
If $u$ has a loop, $u'$ receives a loop of the same sign, and $uu'$
becomes an edge whose sign is $\varepsilon$ times that of the loop.
Equivalently, the row and the column of $u'$ in $A(G)$ are $\varepsilon$
times those of $u$. In particular, if $u$ has no loop, $u'$ is a false
twin of $u$.
Conversely, if the rows of two vertices $u$ and $v$ in $A(G)$ agree up to
sign, so do their columns, by symmetry, and $u$ is a copy of $v$ in this
sense. Then, $A(G)$ is TE if and only if $A(G-u)$ is, and similarly for TU.
Moreover, $G-u$ is connected, as every neighbor of $u$ other than $v$ is
a neighbor of $v$, and it is complete bipartite if and only if $G$ is.
Throughout the proofs, we may therefore assume that no two rows
of $A(G)$ agree up to sign.

In Section~\ref{sec:blocks}, we characterize the connected signed
bipartite graphs $G$ for which $A(G)$ is TE.
Through the bipartite double cover of $G$, this yields the following
result, proved in Section~\ref{sec:graph-consequences}.

\begin{theorem}\label{cor:odd-cycle}
Let $G$ be a connected loopless nonbipartite signed graph.
Then, $A(G)$ is TE if and only if $G$ is obtained from a signed
odd cycle by duplicating vertices up to sign.
\end{theorem}

For unsigned graphs, this is~\cite[Theorem~2.61]{pisanu}.
Section~\ref{sec:sym-algorithms} reduces the recognition of symmetric TE
matrices, loops included, to a single TU test.

\subsection{Bipartite signed graphs}\label{sec:blocks}

Let $G$ be a connected signed bipartite graph with vertex classes
$R$ and $C$. Ordering the rows of $A(G)$ by $R,C$ and its columns
by $C,R$ gives the direct sum of $A(G)[R,C]$ and $A(G)[C,R]$.
Thus, $A(G)$ is TE if and only if both blocks are TE.
Since the blocks are transposes of one another, $A(G)$ is TU
if and only if $G$ contains no non-TU Eulerian
subgraph~\cite{camion,padberg}.
By Theorem~\ref{th:graph}, $A(G)$ is TE if and only if $G$ contains no
Eulerian obstruction, with its outside vertex in $C$ or in $R$, and
neither block contains a submatrix equivalent to $F_4$ or $F_6$.
Theorem~\ref{th:incomplete} shows that the obstructions suffice unless
$G$ is complete bipartite, the case of Theorem~\ref{th:complete}.

\begin{lemma}\label{lem:square}
Let $G$ be a connected signed bipartite graph in which, for every
negative four-cycle, every vertex outside it has an even number of
neighbors on it.
If $G$ contains a negative four-cycle, then $G$ is complete bipartite.
\end{lemma}

\begin{proof}
Two vertices of a four-cycle are \emph{opposite} if they are not adjacent
on it. In a negative four-cycle, opposite vertices have the same
neighbors, for otherwise some vertex would have exactly one neighbor on the
cycle.
Let $uxvyu$ be a negative four-cycle, with $u,v\in R$, and let $z$ be a
neighbor of $x$, hence of $y$. As $w_{ux}w_{uy}=-w_{vx}w_{vy}$, the
product $w_{zx}w_{zy}$ differs from one of these two products, so $z$ is
opposite $u$ or $v$ on a negative four-cycle and has the same neighbors
as $u$. Similarly, every neighbor of $u$ has the same neighbors as $x$.
Thus, the neighbors of $u$ and of $x$ induce a complete bipartite
connected component, namely $G$.
\end{proof}

\begin{theorem}\label{th:incomplete}
Let $G$ be a connected signed bipartite graph that is not complete
bipartite. The following are equivalent.
\begin{enumerate}
\renewcommand{\theenumi}{(\roman{enumi})}
\renewcommand{\labelenumi}{\theenumi}
\item\label{it:incomplete-te}
$A(G)$ is TE.
\item\label{it:incomplete-parity}
For every minimal non-TU Eulerian subgraph $H$ of $G$, every vertex
outside $H$ has an even number of neighbors in $H$.
\item\label{it:incomplete-dup}
$A(G)$ is TU, or $G$ is obtained from one of its minimal non-TU Eulerian
subgraphs by duplicating vertices up to sign.
\end{enumerate}
\end{theorem}

\begin{proof}
\noindent\textit{\ref{it:incomplete-te}}~$\Rightarrow$~\textit{\ref{it:incomplete-parity}}\quad
By Theorem~\ref{th:graph}, both $A(G)[R,C]$ and $A(G)[C,R]$
satisfy~\eqref{eq:parity-col}, which gives~\textit{\ref{it:incomplete-parity}}
for the vertices in $C$ and in $R$, respectively.

\smallskip
\noindent\textit{\ref{it:incomplete-parity}}~$\Rightarrow$~\textit{\ref{it:incomplete-te}}\quad
Negative four-cycles are minimal non-TU Eulerian subgraphs, so
Lemma~\ref{lem:square} excludes them. Hence, whichever class indexes the
rows, every pivot graph is edgeless, and both blocks are TE by
Theorem~\ref{th:graph}~\textit{\ref{it:graph-pivot}}.

\smallskip
\noindent\textit{\ref{it:incomplete-te}}~$\Rightarrow$~\textit{\ref{it:incomplete-dup}}\quad
Let $A(G)$ be TE but not TU, and assume that no two rows of $A(G)$ agree
up to sign. Let $H$ be a minimal non-TU Eulerian subgraph of $G$. We show
that $H=G$. Otherwise, some $y\notin V(H)$ has a neighbor in $H$, and by
symmetry $y\in C$. Let $I=R\cap V(H)$ and $J=C\cap V(H)$. As
$S=A(G)[I,J]$ is MNTU, hence nonsingular, replacing some column $x$ of $S$
by $A(G)[I,\{y\}]$ gives a nonsingular matrix $S'$.
As $A(G)$ is TE, $|\det S'|=|\det S|=2$, and since $S$ has a maximal
minor $\pm1$ on each proper subset of its rows, all minors of $S'$ on
these rows lie in $\signs$. Hence, $S'$ is MNTU, and replacing $x$ by $y$
in $H$ gives another minimal non-TU Eulerian subgraph.
By the Eulerian property for the vertices of $I$ and
by~\textit{\ref{it:incomplete-parity}} for the others, every vertex of
$R$ has an even number of neighbors in both subgraphs.
Hence, $x$ and $y$ have the same neighbors. As Lemma~\ref{lem:square}
excludes negative four-cycles, their rows agree up to sign, a
contradiction.

\smallskip
\noindent\textit{\ref{it:incomplete-dup}}~$\Rightarrow$~\textit{\ref{it:incomplete-te}}\quad
A TU matrix is TE. If $G$ arises from a minimal non-TU Eulerian subgraph
$H$ by duplicating vertices up to sign, the two blocks of $A(H)$ are MNTU,
hence TE, as all their proper row subsets are TU. Thus, $A(H)$ and $A(G)$
are TE.
\end{proof}

\begin{lemma}\label{lem:pivot-minors}
Let $G$ be a complete bipartite signed graph. No pivot graph of $G$
contains a non-TU Eulerian subgraph if and only if every nonzero minor of
$A(G)[R,C]$ of order $k\ge2$ has absolute value $2^{k-1}$. In this case,
$A(G)$ is TE.
\end{lemma}

\begin{proof}
As $G$ is complete bipartite, $D^{ij}$ is indexed by $R\setminus\{r_i\}$
and $C\setminus\{c_j\}$, and the pivot graph at $r_ic_j$ contains no
non-TU Eulerian subgraph if and only if $D^{ij}$ is
TU~\cite{camion,padberg}.
Every square submatrix of $A(G)[R,C]$ of order $k\ge2$ contains some
entry $(i,j)$ and satisfies~\eqref{eq:minor} for it with $t=k-1$, which
gives the equivalence.
In this case, in $A(G)[R,C]$ and in its transpose, the nonzero minors of
each order agree in absolute value, so both blocks of $A(G)$ are TE.
\end{proof}

\begin{theorem}\label{th:complete}
Let $G$ be a complete bipartite signed graph with at least one edge.
Then, $A(G)$ is TE if and only if either no pivot graph of $G$ contains a
non-TU Eulerian subgraph, or $G$ is obtained from $G(H_4)$ or $G(H_6)$ by
switching and duplicating vertices up to sign.
\end{theorem}

\begin{proof}
\noindent$(\Leftarrow)$
The first case is Lemma~\ref{lem:pivot-minors}. In the second, the
blocks of $A(G)$ arise from matrices equivalent to $H_r$ and $H_r\tr$,
for some $r\in\{4,6\}$, by duplicating rows and columns up to sign.
By Theorem~\ref{th:minimal}, $H_r$ is TE as a proper submatrix of the
minimally non-TE matrix $F_r$, and $H_r\tr$ is TE as a submatrix of the
TE matrix $F_r\tr$.

\smallskip
\noindent$(\Rightarrow)$
Let $A(G)$ be TE, and suppose that some pivot graph contains a non-TU
Eulerian subgraph. By Lemma~\ref{lem:pivot-minors}, some
$S=A(G)[I,J]$ with $|I|=|J|=k\ge2$ satisfies $|\det S|>2^{k-1}$.
Extend the rows indexed by $I$ to a row basis of $A(G)[R,C]$. These rows
have the same support, so they form a te-interlace, in which every
proper subset of $t$ rows has equideterminant
$2^{t-1}$~\cite[Lemma~3.9 and Remark~3.36]{cgv}. Hence, $I$ indexes the
whole basis, and the rows of $A(G)[I,C]$ form a thick te-interlace.
By~\cite[Corollary~3.34]{cgv}, each column of $A(G)[I,C]$ agrees up to
sign with a column of $S$. As the rows indexed by $I$ span those of
$A(G)[R,C]$, each column of $A(G)[R,C]$ agrees up to sign with a column
indexed by $J$. The same argument for $A(G)[C,R]$ shows that each row
agrees up to sign with a row indexed by $I$. Hence, $G$ is obtained from
the subgraph induced by $I\cup J$ by duplicating vertices up to sign.
Finally, $S$ is equivalent to $H_4$ or $H_6$ by~\cite[Corollary~1.2]{cv},
so this subgraph is obtained from $G(H_4)$ or $G(H_6)$ by switching.
\end{proof}

\begin{corollary}\label{cor:induced-cycle}
Let $G$ be a connected signed bipartite graph that is not complete
bipartite. If $G$ contains an induced cycle $Z$ of weighted length
$2$ modulo~$4$, then $A(G)$ is TE if and only if $G$ is obtained
from $Z$ by duplicating vertices up to sign.
\end{corollary}

\begin{proof}
Each proper induced subgraph of $Z$ is a forest, so $Z$ is a minimal
non-TU Eulerian subgraph, and $A(Z)$ is nonsingular and TE.

\smallskip
\noindent$(\Rightarrow)$
Let $A(G)$ be TE. As $A(Z)$ is nonsingular, the rows of $A(G)$ indexed by
$V(Z)$ pairwise disagree up to sign, so we may assume that no two rows of
$A(G)$ agree up to sign without deleting any vertex of $Z$. As $A(G)$ is
not TU, Theorem~\ref{th:incomplete} shows that $G$ is a minimal non-TU
Eulerian subgraph. As it contains $Z$, $G=Z$.

\smallskip
\noindent$(\Leftarrow)$
Duplicating vertices up to sign preserves TE.
\end{proof}

For unsigned bipartite graphs, Corollary~\ref{cor:induced-cycle} contains
\cite[Theorems~2.44 and~2.48, Corollary~2.49]{pisanu}.

\subsection{Nonbipartite signed graphs}\label{sec:graph-consequences}

Let $G$ be a connected nonbipartite signed graph.
Each vertex $v$ of $G$ has two copies $r_v$ and $c_v$ in its
\emph{bipartite double cover} $\widetilde G=G(A(G))$. An edge $uv$
yields the edges $r_uc_v$ and $r_vc_u$, both of sign $w_{uv}$, whereas
a loop at $v$ yields only the edge $r_vc_v$, with the sign of the loop.
Hence, a walk $v_0v_1\cdots v_k$ of $G$ yields the walk
$r_{v_0}c_{v_1}r_{v_2}\cdots$ of $\widetilde G$, which ends at $c_{v_k}$
if $k$ is odd. As $G$ has an odd cycle or a loop, each vertex $v$ lies on
a closed walk of odd length, which yields a walk of $\widetilde G$ from
$r_v$ to $c_v$. As $G$ is connected, so is $\widetilde G$.
The two blocks of $A(\widetilde G)$ are both equal to $A(G)$, so $A(G)$
is TE if and only if $A(\widetilde G)$ is, and the same holds for TU.
If no two rows of $A(G)$ agree up to sign, then no two rows of
$A(\widetilde G)$ do either.

\begin{proof}[Proof of Theorem~\ref{cor:odd-cycle}]
Let $Z$ be a shortest odd cycle in $G$. Then, $Z$ is induced, and
$\widetilde Z$ is a single induced cycle, of weighted length
$2w(E(Z))\equiv2\pmod4$. Since $G$ has no loop, $\widetilde G$
is not complete bipartite.

\smallskip
\noindent$(\Rightarrow)$
Let $A(G)$ be TE. By Corollary~\ref{cor:induced-cycle}, $\widetilde G$ is
obtained from $\widetilde Z$ by duplicating vertices up to sign. Each
row of $A(G)$ thus agrees up to sign with a row indexed by $Z$, and
so does each column. Hence, $G$ arises from $Z$ in the same way.

\smallskip
\noindent$(\Leftarrow)$
Let $G$ be obtained from a signed odd cycle $Z'$ by duplicating
vertices up to sign. As $\widetilde{Z'}$ is a minimal non-TU Eulerian
subgraph, $A(Z')$ is MNTU, hence TE, and so is $A(G)$.
\end{proof}

In the presence of loops, the total equimodularity of $A(G)$ may depend
on their signs.

\begin{corollary}\label{cor:loops}
Let $G$ be a connected signed graph.
\begin{enumerate}
\renewcommand{\theenumi}{(\roman{enumi})}
\renewcommand{\labelenumi}{\theenumi}
\item\label{it:one-loop}
If $G$ has exactly one loop, then $A(G)$ is TE if and only if it is TU.
\item\label{it:opposite-loops}
If two adjacent vertices have loops of opposite signs and $A(G)$
is TE, then every vertex has a loop and every two distinct vertices
are adjacent.
\item\label{it:looped-path}
Let $P$ be an induced path of length $\ell\ge2$ in the graph
obtained from $G$ by deleting all loops. Suppose that among
the vertices of $P$ only its endpoints have loops, of signs
$s$ and $t$ with $st=(-1)^\ell$. Then, $A(G)$ is TE if and only if
$G$ is obtained from the subgraph induced by $V(P)$ by duplicating
vertices up to sign.
\end{enumerate}
\end{corollary}

\begin{proof}
\noindent\textit{\ref{it:one-loop}}\quad
TU matrices are TE. Suppose that $A(G)$ is TE but not TU. We may assume
that no two rows of $A(G)$ agree up to sign, and $G$ still has exactly
one loop. As $A(G)$ is not TU, $G$ has at least two vertices, hence one
without loop, so $\widetilde G$ is not
complete bipartite, and by Theorem~\ref{th:incomplete}, $\widetilde G$ is
a minimal non-TU Eulerian subgraph. Its number of edges is therefore even,
being the sum of the degrees in one class. But the loop of $G$ contributes
one edge to $\widetilde G$, and each other edge of $G$ contributes two, a
contradiction.

\smallskip
\noindent\textit{\ref{it:opposite-loops}}\quad
Let $u$ and $v$ be the two vertices. The four-cycle
$r_uc_ur_vc_vr_u$ of $\widetilde G$ is negative, since the loop
signs are opposite and the sign of $uv$ occurs twice.
By Theorem~\ref{th:graph}, both blocks of $A(\widetilde G)$
satisfy~\eqref{eq:parity-col}, so Lemma~\ref{lem:square} forces
$\widetilde G$ to be complete bipartite. Thus, $A(G)$ has no zero entries.

\smallskip
\noindent\textit{\ref{it:looped-path}}\quad
Let $H$ be the subgraph of $G$ induced by $V(P)$.
In $\widetilde H$, the edges corresponding to the two loops join
the two copies of $P$ at their ends. The result is an induced cycle of
$\widetilde G$, of weighted length
$2w(E(P))+s+t\equiv2\ell+s+t\equiv2\pmod4$ as $st=(-1)^\ell$.
Since the internal vertices of $P$ have no loop, $\widetilde G$
is not complete bipartite.

$(\Rightarrow)$ If $A(G)$ is TE, Corollary~\ref{cor:induced-cycle} shows
that $\widetilde G$ is obtained from $\widetilde H$ by duplicating vertices
up to sign, and as in the proof of Theorem~\ref{cor:odd-cycle}, $G$ is
obtained from $H$ in the same way.

$(\Leftarrow)$ As $\widetilde H$ is a minimal non-TU Eulerian subgraph,
$A(\widetilde H)$ and $A(H)$ are TE, and so is any graph obtained from $H$
by duplicating vertices up to sign.
\end{proof}

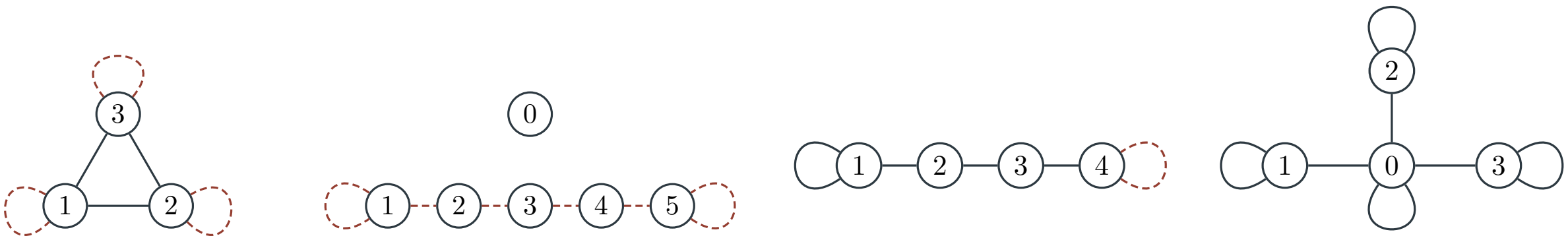
\begin{figure}[H]
\centering
\resizebox{.481\linewidth}{!}{%
\begin{tikzpicture}[manuscript graph]
  \node[vertex] (a1) at (0,0) {$1$};
  \node[vertex] (a2) at (1.34,0) {$2$};
  \node[vertex] (a3) at (.67,1.16) {$3$};
  \draw (a1)--(a2)--(a3)--(a1);
  \path (a1) edge[negative edge,loop,out=150,in=225,min distance=9mm] (a1)
        (a2) edge[negative edge,loop,out=-45,in=30,min distance=9mm] (a2)
        (a3) edge[negative edge,loop,out=50,in=130,min distance=9mm] (a3);
  \node[panel label] at (.67,-.88) {(a) $A_3$};
  \begin{scope}[xshift=4.08cm]
    \foreach \i/\x in {1/0,2/.90,3/1.80,4/2.70,5/3.60}{
      \node[vertex] (p\i) at (\x,0) {$\i$};
    }
    \node[vertex] (p0) at (1.80,1.16) {$0$};
    \draw[negative edge] (p1)--(p2)--(p3)--(p4)--(p5);
    \path (p1) edge[negative edge,loop,out=145,in=215,min distance=9mm] (p1)
          (p5) edge[negative edge,loop,out=-35,in=35,min distance=9mm] (p5);
    \node[panel label] at (1.80,-.88) {(b) Negative entries of $A_6$};
  \end{scope}
\end{tikzpicture}}\hfill
\resizebox{.501\linewidth}{!}{%
\begin{tikzpicture}[manuscript graph]
  \foreach \i/\x in {1/0,2/1,3/2,4/3}{
    \node[vertex] (p\i) at (\x,.38) {$\i$};
  }
  \draw (p1)--(p2)--(p3)--(p4);
  \path (p1) edge[draw,loop,out=145,in=215,min distance=9mm] (p1)
        (p4) edge[negative edge,loop,out=-35,in=35,min distance=9mm] (p4);
  \node[panel label] at (1.50,-.97) {(c) Opposite loop signs};
  \begin{scope}[xshift=5.26cm]
    \node[vertex] (z) at (1.32,.38) {$0$};
    \node[vertex] (x1) at (0,.38) {$1$};
    \node[vertex] (x2) at (1.32,1.55) {$2$};
    \node[vertex] (x3) at (2.64,.38) {$3$};
    \draw (z)--(x1) (z)--(x2) (z)--(x3);
    \path (z) edge[draw,loop,out=-55,in=-125,min distance=9mm] (z)
          (x1) edge[draw,loop,out=145,in=215,min distance=9mm] (x1)
          (x2) edge[draw,loop,out=55,in=125,min distance=9mm] (x2)
          (x3) edge[draw,loop,out=-35,in=35,min distance=9mm] (x3);
    \node[panel label] at (1.32,-.97) {(d) Looped claw};
  \end{scope}
\end{tikzpicture}}
\caption{Four signed graphs $G$ for which $A(G)$ is TE.
Solid edges and loops are positive and dashed ones are negative.
In~(b) only the negative edges and loops are drawn. Every other
entry of $A_6$, including the diagonal entry at $0$, is $+1$.}
\label{fig:complete}
\end{figure}

Figure~\ref{fig:complete} illustrates Theorems~\ref{th:incomplete}
and~\ref{th:complete} on $\widetilde G$.
In~(a) and~(b), $\widetilde G$ is complete bipartite.
The matrix $A_3=\one\one\tr-2I_3$ of~(a) has determinant $4$, and its
nonzero minors of order two are $\pm2$, so Lemma~\ref{lem:pivot-minors}
applies.
For~(b), let $Q_5$ be the adjacency matrix of the unsigned path on
$1,\ldots,5$ with a loop at each endpoint. Then,
$A(G)=A_6=\left[\begin{smallmatrix}1&\one\tr\\
\one&\one\one\tr-2Q_5\end{smallmatrix}\right]$ has $D^{00}=Q_5$, and as
$G(Q_5)$ is a ten-cycle, $Q_5$ agrees with $I_5+P_5$ up to row and column
permutations. Thus, $A_6$ is a symmetric representative of $H_6$.
Similarly, $\one\one\tr-2I_4$ is equivalent to $H_4$, as
$D^{ii}=\one\one\tr-I_3$ is a column permutation of $I_3+P_3$.
In~(c) and~(d), $\widetilde G$ is not complete bipartite.
Graph~(c) is an instance of
Corollary~\ref{cor:loops}~\textit{\ref{it:looped-path}}, and reversing one
loop sign makes $A(G)$ TU. In~(d), $A(G)$ is the MNTU matrix formed by
the first four columns in Figure~\ref{fig:chorded}.

\subsection{Recognition of totally equimodular symmetric matrices}\label{sec:sym-algorithms}

For any signed graph $G$, possibly disconnected, the two blocks of
$A(\widetilde G)$ equal $A(G)$. We apply Theorems~\ref{th:incomplete}
and~\ref{th:complete} to each connected component of $\widetilde G$
containing an edge and combine the resulting TU tests by taking a
disjoint union.

\begin{algorithm}[H]
\caption{TE recognition for symmetric matrices}\label{alg:symmetric}
\begin{pseudocode}
  {The adjacency matrix $A(G)$ of a signed graph $G$, possibly with loops.}
  {Whether $A(G)$ is TE.}
\AlgStep Construct $\widetilde G$ and let $T$ consist of one isolated vertex.
\AlgStep \textbf{For each} connected component $K$ of $\widetilde G$ containing an edge \textbf{do}
\AlgStep[1.2em] Form $K_0$ by retaining one vertex for each distinct row of $A(K)$ up to sign.
\AlgStep[1.2em] \textbf{If} $K$ is not complete bipartite \textbf{then}
\AlgStep[2.4em] \textbf{For each} $v\in V(K_0)$, add a disjoint copy of $K_0-v$ to $T$.
\AlgStep[1.2em] \textbf{Else if} $K_0$ is isomorphic up to switching to neither $G(H_4)$ nor $G(H_6)$ \textbf{then}
\AlgStep[2.4em] \textbf{For each} edge of $K$, add a disjoint copy of the pivot graph at this edge to $T$.
\AlgStep \textbf{Return yes} if and only if $A(T)$ is TU.
\end{pseudocode}
\end{algorithm}

\begin{theorem}\label{th:recognition}
Given a signed graph $G$, one can construct in polynomial time
a signed bipartite graph $T$ such that $A(G)$ is TE if and only
if $A(T)$ is TU. In particular, symmetric TE matrices can be
recognized in polynomial time.
\end{theorem}

\begin{proof}
In this proof, steps refer to Algorithm~\ref{alg:symmetric}, and $n=|V(G)|$.

\smallskip
\noindent\textit{Step~1.}\quad
The two blocks of $A(\widetilde G)$ equal $A(G)$, so $A(G)$ is TE if and
only if $A(K)$ is TE for every connected component $K$ of $\widetilde G$
containing an edge. Starting $T$ with an isolated vertex makes $A(T)$
well defined even if no graph is added.

\smallskip
\noindent\textit{Steps~2--3.}\quad
Let $K$ be a connected component considered at step~2. Since $K$ arises
from the graph $K_0$ of step~3 by duplicating vertices up to sign, $A(K)$
is TE if and only if $A(K_0)$ is. Moreover, $K_0$ is connected, no two
rows of $A(K_0)$ agree up to sign, and $K_0$ is complete bipartite if and
only if $K$ is.

\smallskip
\noindent\textit{Steps~4--5.}\quad
If $K$ is not complete bipartite, step~5 adds the graphs $K_0-v$. All of
them have TU adjacency matrices if and only if $K_0$ has no proper induced
non-TU Eulerian subgraph, that is, if and only if $A(K_0)$ is TU or $K_0$
is a minimal non-TU Eulerian subgraph. As no two rows of $A(K_0)$ agree up
to sign, Theorem~\ref{th:incomplete} shows that this holds if and only if
$A(K_0)$ is TE.

\smallskip
\noindent\textit{Steps~6--7.}\quad
If $K$ is complete bipartite, Theorem~\ref{th:complete} applies. As no two
rows of $A(K_0)$ agree up to sign, $K$ is obtained from $G(H_4)$ or
$G(H_6)$ by switching and duplicating vertices up to sign exactly when
$K_0$ is isomorphic up to switching to $G(H_4)$ or $G(H_6)$. In this
case, $A(K)$ is TE, and step~6 adds nothing. Otherwise, $A(K)$ is TE if
and only if no pivot graph of $K$ contains a non-TU Eulerian subgraph,
that is, if and only if every pivot graph added at step~7 has a TU
adjacency matrix.

\smallskip
\noindent\textit{Step~8.}\quad
As disjoint unions of graphs correspond to direct sums of adjacency
matrices, $A(T)$ is TU if and only if $A(G)$ is TE.

\smallskip
\noindent\textit{Running time.}\quad
Step~5 adds $O(n)$ graphs, and step~7 adds $O(n^2)$ graphs, each on at most
$2n$ vertices. Hence, $T$ has $O(n^3)$ vertices and is constructed in
polynomial time. Total unimodularity can be tested in polynomial
time~\cite{seymour,truemperTU}.
\end{proof}

Conversely, TU recognition reduces to symmetric TE recognition. Given
$M\in\signs^{m\times n}$, we form $G$ from $G(M)$ by attaching a new
pendant vertex to each vertex through a positive edge, and let $R$ and
$C$ be the classes of $G$ containing those of $G(M)$. As no Eulerian
subgraph contains a pendant edge, if $M$ is TU, then $G$ contains no
non-TU Eulerian subgraph, and $A(G)$ is TU.
Otherwise, let $H$ be a minimal non-TU Eulerian subgraph of $G(M)$.
A new vertex of $C$ adjacent to a vertex of $H$ has exactly one neighbor
in $H$, so $A(G)[R,C]$ is not TE by Theorem~\ref{th:graph}.
Hence, $M$ is TU if and only if $A(G)$ is TE.

\section{Conclusion}

Our main result describes the minimally non-TE $0,\pm1$ matrices: apart from two exceptions, each of them arises from an MNTU matrix by adding a column with odd support.
This yields a characterization of total equimodularity by Eulerian obstructions in $G(B)$ and in its pivot graphs, providing the decomposition theorem of Chervet et al.~\cite{cgv} with an analog of Padberg's results on Camion's characterization of TU matrices.
As a byproduct, this characterization turns out to be of some algorithmic interest: when the support admits a TE signing, total equimodularity can be decided in polynomial time regardless of the rank.
This covers every matrix with entries in $\{\pm1\}$, with no further assumption.
As a further consequence, we characterize the case of symmetric matrices.
Through the bipartite double cover, we describe the signed graphs with a TE adjacency matrix, and we show that recognizing them is polynomially equivalent to recognizing TU matrices.

So far, two questions remain open.
The first is whether TE matrices with zero entries can be recognized in polynomial time. By Section~\ref{sec:complexity}, this amounts to detecting an Eulerian obstruction, and the question is open even in the restricted case of $0,1$ matrices, whose pivot graphs are edgeless.
The second question concerns integer programming, which is \NP-hard for TE constraint matrices~\cite{hardbox}: is it solvable in polynomial time when the constraint matrix is symmetric and TE?

\section*{Statements and Declarations}

\paragraph{Funding.}
The author has received funding from the European Union's Horizon
Europe research and innovation programme under the Marie
Sk{\l}odowska-Curie grant agreement No.~101272250.
Funded by the European Union. Views and opinions expressed are however
those of the author only and do not necessarily reflect those of the
European Union or the European Research Executive Agency (REA).
Neither the European Union nor the granting authority can be held
responsible for them.

\paragraph{Competing interests.}
The author declares no competing interests.

\paragraph{Availability of data and materials.}
No datasets were generated or analysed in the course of this
theoretical study.

\paragraph{Use of artificial intelligence.}
ChatGPT (OpenAI) and Claude (Anthropic) were used during the
preparation of this manuscript to assist with the development
and verification of mathematical arguments and the revision
of the manuscript. The author has checked all mathematical
arguments and references and takes full responsibility for
the final content of the manuscript.

\begingroup
\small
\setlength{\emergencystretch}{2em}
\bibliographystyle{plain}
\bibliography{biblio}
\endgroup
\end{document}